\pdfoutput=1
\documentclass[11pt, a4paper]{article}
\usepackage[a4paper, top=2.5cm, bottom=2.5cm, left=2cm, right=2cm]{geometry}
\usepackage[T1]{fontenc}
\usepackage{lmodern}
\usepackage[english]{babel}
\usepackage{amsmath, amssymb}
\usepackage{graphicx}
\usepackage{booktabs}
\usepackage{xcolor}
\usepackage[numbers,sort&compress]{natbib}
\usepackage{hyperref}

\definecolor{jcpblue}{RGB}{0, 62, 116}
\definecolor{jcpgray}{RGB}{90, 98, 106}

\hypersetup{
    colorlinks=true,
    linkcolor=jcpblue,
    citecolor=jcpblue,
    urlcolor=jcpblue
}

\newcommand{\kb}{\bar{\kappa}}
\newcommand{\ehg}{\varepsilon_{\mathrm{hg}}}

\graphicspath{{figures/}{./}}

\begin{document}

\noindent\textit{\small\color{jcpgray} Preprint submitted to Journal of Computational Physics}
\hfill
\textit{\small\color{jcpgray} December 2026}
\vspace{2pt}
\hrule
\vspace{16pt}

\begin{center}
    {\Large\bfseries PALE: a monolithic phase-field ALE method for capillary breakup, steady flows and global linear stability}

    \vspace{12pt}
    {\normalsize Alfonso Miguel Ga\~n\'an-Calvo\textsuperscript{a}, Jos\'e Mar\'ia L\'opez-Herrera\textsuperscript{a}, Miguel \'Angel Herrada\textsuperscript{a,*}}\\[4pt]
    {\small\textsuperscript{a}\textit{Departamento de Ingenier\'ia Aeroespacial y Mec\'anica de Fluidos, ETSI, Universidad de Sevilla, Camino de los Descubrimientos s/n, 41092 Sevilla, Spain}}\\[4pt]
    {\small\textsuperscript{*}Corresponding author. Email address: \texttt{herrada@us.es}}
\end{center}

\vspace{10pt}

\hrule
\vspace{8pt}
\noindent\textbf{Abstract}\par
\vspace{4pt}
\noindent
Capillary two-phase flows are computed either with interface-capturing methods, such as volume-of-fluid (VOF), or with interface-fitted arbitrary Lagrangian--Eulerian (ALE) methods, such as the Jacobian Analytical Method (JAM).
Modern VOF methods conserve volume, keep spurious currents small and handle topology changes, but the explicit treatment of surface tension usually limits their time step.
JAM is fully implicit and computes steady solutions and their linear stability directly, but its mapping becomes singular at pinch-off.
We present PALE (phase-field ALE), a method that combines features of both.
A conservative phase field carries the interface, and an elliptic mapping concentrates around it a structured mesh that stays regular through breakup.
Capillary forces are added with a balanced continuum surface force.
Flow, phase field and mesh form one Newton system, advanced implicitly with a step controlled by the local truncation error.
PALE is compared with JAM and with the adaptive VOF code Basilisk.
Static and oscillating drops show small spurious currents, and the viscous oscillation is reproduced within $1\%$ in frequency and about $5\%$ in damping rate.
PALE follows the primary and the secondary pinch-off of a liquid bridge on one mesh, with pinch-off times within $1\%$ of the references.
In the bridge and in a pendant drop, the interface shapes match the references until the neck radius falls to about two interface thicknesses; the thinning speed departs from them earlier.
For a globally unstable jet, PALE computes the steady state directly, and its leading eigenvalue agrees with that of JAM within $2\%$.

\vspace{6pt}
\vspace{8pt}
\hrule

\vspace{14pt}

\section{Introduction}
\label{sec:intro}

Capillary two-phase flows with large interface deformations and topological transitions, such as the breakup of a liquid bridge, the detachment of a pendant drop, the formation of satellites or coalescence, place two demands on a numerical method \cite{Eggers2008,Tryggvason2011,Castrejon2015}: (a) it must resolve the capillary pressure balance at the interface over length scales that shrink by orders of magnitude as the minimum neck radius $h_{\min}$ tends to zero, and (b) it must survive the change of topology and remain efficient both in the slow phases of the evolution and in the fast pinch-off.

Two families of methods address these demands from opposite sides.
In boundary-fitted moving-mesh methods the interface is a boundary of the computational domain \cite{Thompson1982,Hirt1974}, so the kinematic and stress conditions are imposed on it directly and the interfacial region is resolved with few degrees of freedom.
Finite-element and finite-volume arbitrary Lagrangian--Eulerian (ALE) formulations of this kind, with elliptic or pseudo-solid mesh motion \cite{Wilkes1999,Cairncross2000,Notz2004,Heil2006}, interface tracking on moving finite volumes \cite{Tukovic2012} and force-balanced or curved interface-conforming discretizations \cite{Cheng2020,ChenLuo2026}, have been used to follow drop formation, the breakup of liquid bridges and the contraction of filaments and sheets up to the vicinity of pinch-off \cite{Wilkes1999,Notz2004,Li2016,Wee2024}.
One member of this family is the Jacobian Analytical Method (JAM) of Herrada and Montanero \cite{Herrada2016,Herrada2025}, which maps each phase onto a fixed rectangle, generates the transformed equations and their Jacobian symbolically, and solves all unknowns together by Newton iterations.
Because it is fully implicit, JAM can compute steady solutions directly, without time marching, and these serve as base flows for global linear stability analysis.

Interface-capturing methods---volume-of-fluid (VOF) \cite{Tryggvason2011,Popinet2009}, level-set \cite{Olsson2005} and phase-field methods \cite{Jacqmin1999,Ding2007,Chiu2011,Chen2026}---represent the interface implicitly on a grid that does not follow it, so breakup and coalescence need no special treatment.
The adaptive solver Basilisk \cite{Basilisk,Popinet2009}, successor of Gerris \cite{Popinet2003}, combines geometric VOF advection, height-function curvature and a balanced-force continuum surface force \cite{Brackbill1992,Francois2006,Popinet2018}, and is the reference of this kind used in this paper.

The numerical simulation of capillary two-phase flows faces three typical limitations: (a) the computation cannot be continued through topological changes such as breakup, (b) the time step is bounded by the capillary limit, and (c) steady states, in particular unstable ones, and their global linear stability are not directly accessible.
Fitted methods such as JAM are free of (b) and (c) but suffer from (a): the mapping becomes singular when the interface pinches, so the computation cannot be continued through breakup without rebuilding the domain.
Capturing methods avoid (a) but usually suffer from (b) and (c).
When surface tension is treated explicitly, as in Basilisk, the time step is bounded by the capillary limit $\Delta t \propto \Delta x^{3/2}$ \cite{Brackbill1992,Denner2015}, and the resolution must follow the interface by adaptive refinement.
Moreover, the widely used implementations advance in time with explicit or segregated schemes, so a steady state is reached only by time marching, which fails when that state is unstable; fully coupled implicit solvers are much less common in this family.

Phase-field methods describe the interface by an order parameter $C$ that varies smoothly across a band of thickness $\varepsilon$.
In the classical formulations, $C$ obeys either the fourth-order Cahn--Hilliard equation, which conserves the volume of each phase \cite{Jacqmin1999,Ding2007}, or the second-order Allen--Cahn equation, which is simpler to solve but does not conserve volume and moves the interface by its curvature.
Conservative second-order formulations remove both drawbacks.
Olsson and Kreiss \cite{Olsson2005} balanced a compressive flux $C(1-C)\,\mathbf{n}$ against diffusion in the reinitialization step of a conservative level-set method; Sun and Beckermann \cite{Sun2007} subtracted the curvature term from the Allen--Cahn equation, so that the flow advects the interface while its equilibrium profile is kept; and Chiu and Lin \cite{Chiu2011} wrote this curvature-free equation in conservative flux form and in physical time.
This last equation, with the mobility scaling of Chen et al.\ \cite{Chen2026}, is the one used in PALE.
Phase-field methods have a further limitation: when surface tension is written through the chemical potential \cite{Jacqmin1999}, the capillary force is tied to the instantaneous diffuse profile; Chen et al.\ \cite{Chen2026} replace it by a curvature-based force with a smoothed delta function whose integral across the interface remains one when the profile is out of equilibrium.

We propose a third route that combines a single structured moving mesh ($r$-adaptivity \cite{Thompson1985,Huang2011,Li2001}) with a diffuse interface.
Mesh redistribution has been coupled to phase-field models of two-phase flow before \cite{Tan2007,Shen2009}; however, in those works the mesh update is decoupled from the physical equations in an alternating or sequential manner, and the flow and phase field are advanced with segregated or projection schemes.
The present work embeds this combination in the JAM framework: to the best of our knowledge, it is the first method to solve the Navier--Stokes equations, the phase-field equation and the $r$-adaptive elliptic mesh equations simultaneously in a single implicit Newton system with an analytical Jacobian.

We call the resulting method PALE (phase-field arbitrary Lagrangian--Eulerian).
A Winslow elliptic mapping \cite{Winslow1966} concentrates the mesh nodes around the $C = 0.5$ level set and, since the interface is not a boundary of the mapping, stays regular through pinch-off.
Capillary forces are added with the balanced continuum surface force method \cite{Brackbill1992,Popinet2009}, with the smoothed delta function of Chen et al.\ \cite{Chen2026}.
As in JAM, the time step is controlled by the local truncation error rather than by a stability limit, steady base flows, including unstable ones, are computed by dropping the time derivatives, and their global linear stability follows from the same Jacobian.

The contributions of the paper are: (a) a monolithic formulation in which the Navier--Stokes equations, the phase-field equation and the elliptic mesh equations are solved in one Newton system with an analytical Jacobian, and which crosses pinch-off on a single structured mesh; (b) a discretization of the curvature and of the capillary force on the moving staggered mesh that is balanced with the pressure gradient (Section~\ref{sec:csf}); (c) isotropic and directional mesh monitors, the latter reducing the number of nodes needed in slender geometries (Section~\ref{sec:pendant_drop}); and (d) the direct computation of unstable steady states with a diffuse interface, and of their global linear stability from the same Jacobian (Section~\ref{sec:steady_jet}).
In the tests of Section~\ref{sec:results}, spurious currents remain small and the interface shapes agree with the sharp-interface references of JAM and Basilisk until the neck radius falls to about two interface thicknesses; the speed at which the neck thins is more sensitive and departs from them earlier (Section~\ref{sec:pendant_drop}).

Section~\ref{sec:method} presents the formulation and the numerical method, Section~\ref{sec:results} the four test problems, and Section~\ref{sec:conclusions} the conclusions.
Phase-field regularization constants and auxiliary fluxes are collected in Appendix~\ref{app:implementation}.

\section{Formulation and numerical method}
\label{sec:method}

\subsection{Governing equations}
\label{sec:pale_formulation}

\begin{figure}[htbp]
    \centering
    \includegraphics[width=0.98\textwidth]{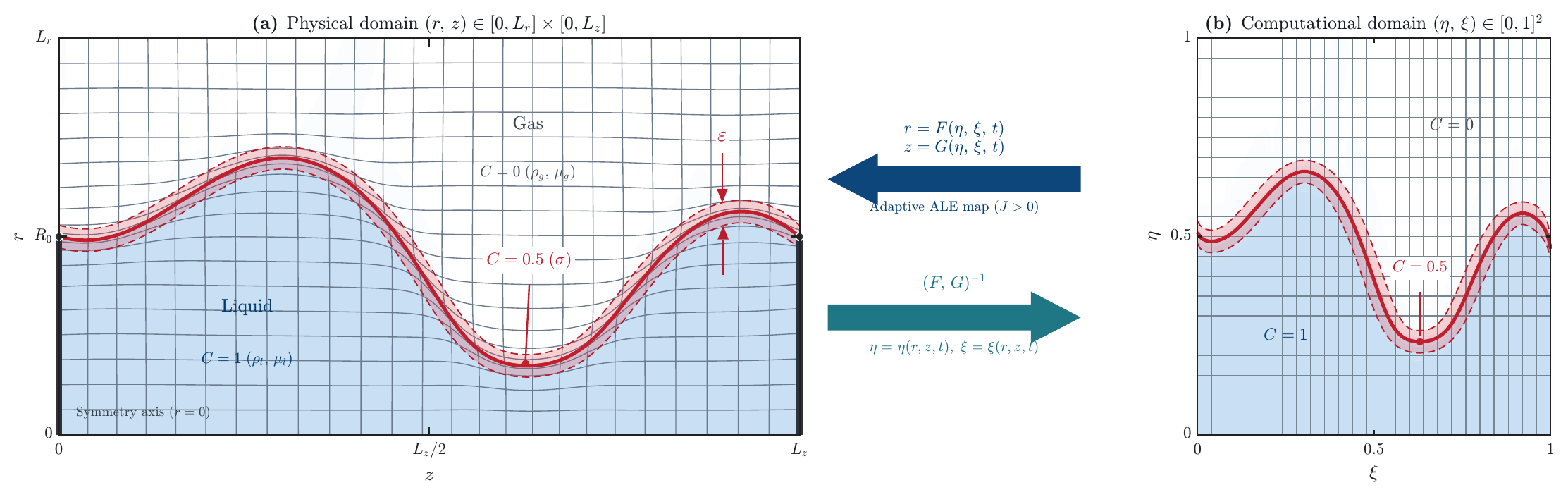}
    \caption{The PALE mapping: (a) meridional physical domain $(r, z) \in [0, L_r] \times [0, L_z]$ with the two phases separated by the $C = 0.5$ contour and its diffuse band of thickness of order $\varepsilon$; (b) fixed computational domain $(\eta, \xi) \in [0, 1]^2$, related to (a) by $r = F(\eta, \xi, t)$, $z = G(\eta, \xi, t)$.}
    \label{fig:mapping_schematic}
\end{figure}

We consider axisymmetric flows of two immiscible incompressible Newtonian fluids in a meridional domain $(r, z) \in [0, L_r] \times [0, L_z]$ (Figure~\ref{fig:mapping_schematic}a), where $r$ and $z$ are the radial and axial coordinates and $L_r$ denotes the radial extent of the domain.
The liquid has density $\rho_l$ and viscosity $\mu_l$, the gas $\rho_g$ and $\mu_g$, and the surface tension $\sigma$ is constant.
The density and viscosity ratios are $\rho_2 \equiv \rho_g/\rho_l$ and $\mu_2 \equiv \mu_g/\mu_l$.
The phase field $C(r, z, t)$ equals $1$ in the liquid and $0$ in the gas and varies between them across a band of thickness of order $\varepsilon$; the interface is the contour $C = 0.5$.

In dimensionless form, $C$ obeys the conservative phase-field equation of Chiu and Lin \cite{Chiu2011},
\begin{equation}
    \frac{\partial C}{\partial t} + \nabla \cdot (\mathbf{v} C) = \nabla \cdot \left[ M \left( \nabla C - \frac{C(1 - C)}{\sqrt{2}\,\varepsilon}\,\mathbf{n} \right) \right],
    \qquad \mathbf{n} = \frac{\nabla C}{|\nabla C|},
    \label{eq:allen_cahn}
\end{equation}
where $\mathbf{v} = (u, w)$ is the velocity ($u$ radial, $w$ axial) and $\mathbf{n}$ is the unit normal, which points into the liquid.
The right-hand side contains only second derivatives (hence ``second-order'', in contrast with the fourth-order Cahn--Hilliard equation \cite{Jacqmin1999,Ding2007}) and vanishes for the profile $C = \tfrac{1}{2}\bigl[1 - \tanh\bigl(d/(2\sqrt{2}\,\varepsilon)\bigr)\bigr]$, with $d$ the signed distance to the interface, positive in the gas; the maximum gradient of this profile is $g_{\max} = 1/(4\sqrt{2}\,\varepsilon)$.
For the dimensionless mobility $M \equiv \mathrm{Pe}^{-1} = M^*/(UL)$ we adopt the scaling of Chen et al.\ \cite{Chen2026},
\begin{equation}
    M = \lambda_{\mathrm{pf}}\,\varepsilon^2,
    \label{eq:mobility}
\end{equation}
where $\varepsilon \equiv \mathrm{Cn} = \epsilon_{\mathrm{dim}}/L$ is the Cahn number and $\lambda_{\mathrm{pf}} = (\mathrm{Pe}\,\mathrm{Cn}^2)^{-1}$ is a dimensionless constant (corresponding dimensionally to a relaxation rate scaled with the characteristic inverse time $U/L$, i.e.\ $t_c^{-1}$ in the breakup problems and $U/R_0$ in the steady jet).

The velocity and the pressure $p$ obey
\begin{align}
    \nabla \cdot \mathbf{v} &= 0, \label{eq:continuity_gen} \\
    \rho(C) \left( \frac{\partial \mathbf{v}}{\partial t} + \mathbf{v} \cdot \nabla \mathbf{v} \right)
    &= -\nabla p + \frac{1}{\mathrm{Re}}\,\nabla \cdot \left[ \mu(C)\bigl(\nabla \mathbf{v} + (\nabla \mathbf{v})^{\top}\bigr) \right]
    + \frac{1}{\mathrm{We}}\,\kappa\,\nabla \Psi(C) + \mathbf{f}_g,
    \label{eq:momentum_gen}
\end{align}
with $\rho(C) = \rho_2 + (1 - \rho_2)C$, $\mu(C) = \mu_2 + (1 - \mu_2)C$, curvature $\kappa = -\nabla \cdot \mathbf{n}$ (positive for a liquid drop) and
\begin{equation}
    \Psi(C) = 3C^2 - 2C^3 .
    \label{eq:app_psi}
\end{equation}
Since $\nabla \Psi = 6C(1 - C)\nabla C$, the capillary term is the continuum surface force $\sigma\kappa\,\mathbf{n}\,\delta$ of Brackbill et al.\ \cite{Brackbill1992} with the smoothed delta function $\delta = 6C(1 - C)|\nabla C|$ used by Chen et al.\ \cite{Chen2026}, whose integral across the interface is one for any monotonic profile of $C$, not only for the equilibrium one.
Writing it as the gradient of the step function $\Psi$, which goes from $0$ in the gas to $1$ in the liquid, is what allows the balanced discretization of Section~\ref{sec:csf}.
The body force is $\mathbf{f}_g = (\rho(C) - \rho_2)\,\mathcal{G}\,\mathbf{e}_z$, where $\mathbf{e}_z$ points along gravity and $\mathcal{G}$ is the dimensionless gravity defined below; the hydrostatic pressure of the gas has been absorbed in $p$.

The transient capillary problems (liquid bridge, pendant drop, and static or oscillating drop) are made dimensionless with the characteristic radius $R_0$ (disk, nozzle or undisturbed drop radius), the capillary time $t_c = (\rho_l R_0^3/\sigma)^{1/2}$ and the capillary pressure $\sigma/R_0$, so that $\mathrm{We} = 1$, $\mathrm{Re} = 1/\mathrm{Oh}$ with $\mathrm{Oh} = \mu_l/(\rho_l \sigma R_0)^{1/2}$, and $\mathcal{G} = \mathrm{Bo} = \rho_l g R_0^2/\sigma$.
The steady jet is made dimensionless with $R_0$, the mean exit velocity $U$ and $\rho_l U^2$, so that $\mathrm{Re} = \rho_l U R_0/\mu_l$, $\mathrm{We} = \rho_l U^2 R_0/\sigma$ and $\mathcal{G} = \mathrm{Fr}^{-1}$ with $\mathrm{Fr} = U^2/(g R_0)$.
Lengths are given in units of $R_0$ throughout.

\subsection{ALE mapping and mesh equations}
\label{sec:lte_mesh}

The physical domain is mapped onto the fixed unit square $(\eta, \xi) \in [0, 1]^2$ (Figure~\ref{fig:mapping_schematic}b) by
\begin{equation}
    r = F(\eta, \xi, t), \qquad z = G(\eta, \xi, t).
    \label{eq:ale_map}
\end{equation}
The coordinate $\eta$ runs across the domain, from the axis ($\eta = 0$) to the outer boundary ($\eta = 1$), and $\xi$ runs along it.
The functions $F$ and $G$ are not prescribed: they are unknowns of the problem, solved at every time step together with the velocity, the pressure and the phase field, so that the mesh moves with the interface.
A single mapping covers both phases.
Unlike in JAM, the interface is not a coordinate line but the contour $C = 0.5$, which the mesh only has to resolve, not to follow exactly; this is why the mapping does not degenerate when the interface pinches.
Subscripts $\eta$, $\xi$ denote partial derivatives, $F_\eta = \partial F/\partial \eta$ and so on.
The mapping is invertible as long as the determinant of its Jacobian matrix,
\begin{equation}
    J = \det \begin{pmatrix} F_\eta & F_\xi \\ G_\eta & G_\xi \end{pmatrix} = F_\eta G_\xi - F_\xi G_\eta ,
    \label{eq:metric_jacobian}
\end{equation}
remains positive, which the mesh equations below maintain in all the computations, through pinch-off included.
Spatial derivatives follow from the chain rule,
\begin{equation}
    \frac{\partial}{\partial r} = \frac{1}{J}\left( G_\xi \frac{\partial}{\partial \eta} - G_\eta \frac{\partial}{\partial \xi} \right), \qquad
    \frac{\partial}{\partial z} = \frac{1}{J}\left( F_\eta \frac{\partial}{\partial \xi} - F_\xi \frac{\partial}{\partial \eta} \right),
    \label{eq:chain}
\end{equation}
and time derivatives at a fixed physical point are related to those at a fixed mesh node by
\begin{equation}
    \left.\frac{\partial \phi}{\partial t}\right|_{r,z} = \left.\frac{\partial \phi}{\partial t}\right|_{\eta,\xi} - \mathbf{v}_m \cdot \nabla \phi,
    \qquad \mathbf{v}_m = \left.\left( \frac{\partial F}{\partial t}, \frac{\partial G}{\partial t} \right)\right|_{\eta,\xi},
    \label{eq:ale_time}
\end{equation}
so that the convective terms of Eqs.~\eqref{eq:allen_cahn} and \eqref{eq:momentum_gen} act with the velocity $\mathbf{v} - \mathbf{v}_m$ relative to the mesh.
The transformed equations are generated symbolically as in JAM \cite{Herrada2025}.

The mapping is closed by the Winslow equations \cite{Winslow1966,Thompson1985} with a weight $\chi$: the computational coordinates satisfy
\begin{equation}
    \nabla_{rz} \cdot \left(\chi^{-1}\nabla_{rz} \xi\right) = 0, \qquad
    \nabla_{rz} \cdot \left(\chi^{-1}\nabla_{rz} \eta\right) = 0, \qquad
    \nabla_{rz} = \mathbf{e}_r \frac{\partial}{\partial r} + \mathbf{e}_z \frac{\partial}{\partial z},
    \label{eq:winslow_def}
\end{equation}
where $\nabla_{rz}$ is the gradient in the meridional plane $(r, z)$ treated as a planar domain, so that the divergence $\nabla_{rz} \cdot$ has no $1/r$ term, unlike the axisymmetric operator of Eqs.~\eqref{eq:allen_cahn} and \eqref{eq:momentum_gen}.
In one dimension, these equations make the mesh spacing inversely proportional to $\chi$.
Inverted for $X \in \{F, G\}$, they read
\begin{equation}
    a\,X_{\xi\xi} - 2b\,X_{\xi\eta} + c\,X_{\eta\eta} + J^2\left( P_\xi X_\xi + P_\eta X_\eta \right) = 0,
    \label{eq:winslow}
\end{equation}
with $a = F_\eta^2 + G_\eta^2$, $b = F_\xi F_\eta + G_\xi G_\eta$, $c = F_\xi^2 + G_\xi^2$ and control functions
\begin{equation}
    P_\xi = \frac{\nabla_{rz} \chi_\xi \cdot \nabla_{rz} \xi}{\chi_\xi}, \qquad
    P_\eta = \frac{\nabla_{rz} \chi_\eta \cdot \nabla_{rz} \eta}{\chi_\eta}.
    \label{eq:control}
\end{equation}
Two choices of the weights are used.
\begin{itemize}
    \item \emph{Isotropic monitor}: $\chi_\xi = \chi_\eta = \chi_m$, where $\chi_m$ is the solution of
    \begin{equation}
        \chi_m - (\ell_\eta \Delta\eta)^2 \frac{\partial^2 \chi_m}{\partial \eta^2} - (\ell_\xi \Delta\xi)^2 \frac{\partial^2 \chi_m}{\partial \xi^2} = 1 + 4\alpha_C\, s_+(C).
        \label{eq:winslow_iso}
    \end{equation}
    Here $s_+(C)$ is the smooth positive part of $C(1 - C)$ (see Appendix~\ref{app:implementation}), so that $4 s_+ = 1$ on the interface; $\alpha_C$ is the concentration factor; $\Delta\eta$ and $\Delta\xi$ are the uniform cell sizes of the computational mesh on the unit square; and $\ell_\eta$, $\ell_\xi$ are smoothing lengths in cells, which bound the growth rate of the cell size away from the interface.
    \item \emph{Directional monitors}: two weights driven by the orientation of the interface,
    \begin{align}
        \chi_\eta - (\ell_\eta \Delta\eta)^2 \frac{\partial^2 \chi_\eta}{\partial \eta^2} - (\ell_\xi \Delta\xi)^2 \frac{\partial^2 \chi_\eta}{\partial \xi^2}
        &= 1 + 4\alpha_\eta\, s_+(C)\bigl[c_{\mathrm{iso},\eta} + (1 - c_{\mathrm{iso},\eta})\, n_r^2\bigr], \label{eq:winslow_aniso_eta}\\
        \chi_\xi - (\ell_\eta \Delta\eta)^2 \frac{\partial^2 \chi_\xi}{\partial \eta^2} - (\ell_\xi \Delta\xi)^2 \frac{\partial^2 \chi_\xi}{\partial \xi^2}
        &= 1 + 4\alpha_\xi\, s_+(C)\bigl[c_{\mathrm{iso},\xi} + (1 - c_{\mathrm{iso},\xi})\, n_z^2\bigr], \label{eq:winslow_aniso_xi}
    \end{align}
    where $(n_r, n_z)$ is the unit normal of Section~\ref{sec:csf}.
    The isotropic fractions $c_{\mathrm{iso},\eta}, c_{\mathrm{iso},\xi} \in [0, 1]$ split the concentration into a part that does not depend on the orientation of the interface and a part weighted by $n_r^2$ or $n_z^2$: with $c_{\mathrm{iso}} = 1$ each weight reduces to the isotropic monitor, and with $c_{\mathrm{iso}} = 0$ a family of mesh lines is concentrated only where the interface is perpendicular to it.
    Where the interface is nearly parallel to the axis, as along a slender thread, the radial lines are concentrated ($n_r^2 \simeq 1$) and the axial ones are not.
\end{itemize}
In the pendant drop, where the two are compared, runs with the isotropic monitor are denoted PDi and runs with the directional monitors PDd.
The left-hand sides of Eqs.~\eqref{eq:winslow_iso}--\eqref{eq:winslow_aniso_xi} are a Helmholtz, or differential, filter \cite{Germano1986} applied to the source on the right.
Smoothing the monitor function is standard practice in moving-mesh methods \cite{Huang2011}, because it bounds the growth rate of the cell size away from the interface; here the filter is implicit and is solved in the same Newton system as the rest of the unknowns.

The isotropic monitor has three free parameters, $\alpha_C$, $\ell_\eta$ and $\ell_\xi$, and the directional monitors six, $\alpha_\eta$, $\alpha_\xi$, $c_{\mathrm{iso},\eta}$, $c_{\mathrm{iso},\xi}$, $\ell_\eta$ and $\ell_\xi$.
The concentration factor is the main one, since it sets the normal grid spacing at the interface.
Let $\Delta n_{\min}$ be the smallest node spacing normal to the interface, that is, the cell size inside the diffuse band.
Because the band is narrow ($\varepsilon \ll L$), the weight is $\chi \simeq 1$ over most of the domain and one-dimensional Winslow equidistribution gives
\begin{equation}
    \Delta n_{\min} \approx \frac{L\,\Delta}{1 + c_f\,\alpha},
    \label{eq:alpha_rule}
\end{equation}
where $L$ is the size of the physical domain across the interface, $\Delta$ the computational cell size in the same direction, $\alpha$ the corresponding concentration factor and $c_f$ accounts for the smoothing; the spacings measured in the runs of Section~\ref{sec:results} (Section~\ref{sec:solver}) correspond to $c_f \approx 0.43$--$0.47$.
Where the interface is nearly parallel to the axis, as along a bridge, a thread or a jet, its normal is radial and $L = L_r$, $\Delta = \Delta\eta$ and $\alpha = \alpha_C$ or $\alpha_\eta$; where it is perpendicular to the axis, as at the tip of a drop and at the retracting tips after pinch-off, $L = L_z$, $\Delta = \Delta\xi$ and $\alpha = \alpha_C$ or $\alpha_\xi$.
The concentration factor $\alpha_C$ (or $\alpha_\eta$ across a slender thread) is therefore chosen from $L_r$, $\Delta\eta$ and $\varepsilon$ to obtain $N_\varepsilon = \varepsilon/\Delta n_{\min} \approx 1.4$--$3.3$, that is, about $4$ to $9$ cells across the effective thickness $2\sqrt{2}\,\varepsilon$.
The smoothing lengths are of a few cells, $\ell_\eta \approx 2$--$2.5$ and $\ell_\xi \approx 3$--$3.5$; larger values give a smoother mesh but a wider refined band.
In the directional monitors, $\alpha_\xi$ is smaller than $\alpha_\eta$ along slender threads, and isotropic fractions, $c_{\mathrm{iso}}$, of $0.5$ to $0.65$ keep some concentration in both directions where the interface turns, as at the tip of the drop.

\subsection{Curvature and balanced capillary force}
\label{sec:csf}

\begin{figure}[htbp]
    \centering
    \includegraphics[width=0.98\textwidth]{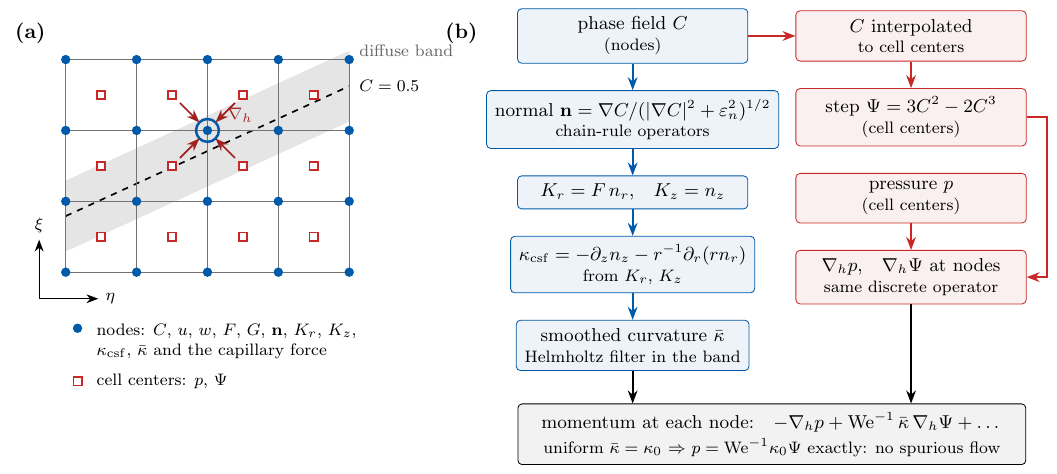}
    \caption{Curvature and balanced capillary force. (a) Location of the unknowns on a patch of the computational mesh crossed by the diffuse band: nodes (filled circles) and cell centers (open squares); the arrows show the four cell centers from which the gradients $\nabla_h p$ and $\nabla_h \Psi$ are computed at a node. (b) Sequence of evaluation: the curvature is computed at the nodes (blue, left), the step function at the cell centers (red, right), and both meet in the momentum equation at the node, where a uniform curvature is balanced exactly by the pressure.}
    \label{fig:csf_stencil}
\end{figure}

The capillary term of Eq.~\eqref{eq:momentum_gen} is built in four steps.
Figure~\ref{fig:csf_stencil}(a) shows where each quantity lives on the mesh, and Figure~\ref{fig:csf_stencil}(b) the order in which the quantities are computed.
The velocity, the mapping, the phase field and the curvature are defined at the nodes, where the momentum equation is imposed; the pressure $p$ and the step function $\Psi$ are defined at the centers of the cells formed by the nodes.

\emph{Step 1: normal.}
At each node the unit normal is computed from the nodal phase field with the chain-rule operators of Eq.~\eqref{eq:chain},
\begin{equation}
    \mathbf{n} = (n_r, n_z) = \frac{\nabla C}{\bigl(|\nabla C|^2 + \varepsilon_n^2\bigr)^{1/2}}, \qquad \varepsilon_n = 10^{-4},
    \label{eq:normal_csf}
\end{equation}
where $\varepsilon_n$ only prevents a division by zero in the bulk of each phase.

\emph{Step 2: curvature.}
Two auxiliary nodal fields, $K_z = n_z$ and $K_r = F n_r = r\,n_r$, are introduced, and the curvature of the axisymmetric interface, the sum of the meridional term $-\partial_z n_z - \partial_r n_r$ and the azimuthal term $-n_r/r$, is evaluated from them with the same chain-rule operators,
\begin{equation}
    \kappa_{\mathrm{csf}} = -\frac{\partial n_z}{\partial z} - \frac{1}{r}\frac{\partial (r n_r)}{\partial r} = -\left(
        \frac{F_\eta\, \partial_\xi K_z - F_\xi\, \partial_\eta K_z}{J}
        + \frac{G_\xi\, \partial_\eta K_r - G_\eta\, \partial_\xi K_r}{F J}
    \right).
    \label{eq:app_kappa_gcl}
\end{equation}
The term $r^{-1}\partial_r(r n_r)$ is kept in that form so that it remains regular on the axis.

\emph{Step 3: smoothed curvature.}
The curvature that enters Eq.~\eqref{eq:momentum_gen} is the nodal field $\kb$, obtained from $\kappa_{\mathrm{csf}}$ by
\begin{equation}
    \bigl(\varepsilon_{wk} + 4 s_+(C)\bigr)\bigl(\kb - \kappa_{\mathrm{csf}}\bigr)
    - (\ell_k \Delta\eta)^2 \frac{\partial^2 \kb}{\partial \eta^2}
    - (\ell_k \Delta\xi)^2 \frac{\partial^2 \kb}{\partial \xi^2} = 0,
    \label{eq:kappa_smooth}
\end{equation}
with $\varepsilon_{wk} = 10^{-3}$ and $\ell_k = 0.35$ cells in all the computations.
Inside the diffuse band, where $4 s_+ \simeq 1$, $\kb$ follows $\kappa_{\mathrm{csf}}$ with a sub-cell smoothing; outside it, where $s_+ \to 0$, the diffusion terms dominate and $\kb$ is extended smoothly from the band, so that the noisy values of $\kappa_{\mathrm{csf}}$ in the bulk, where $\mathbf{n}$ is ill-defined, do not enter.

\emph{Step 4: step function and capillary force.}
At each cell center, $\Psi$ is set to its definition \eqref{eq:app_psi} evaluated with $C$ interpolated from the four surrounding nodes.
The gradients $\nabla_h p$ and $\nabla_h \Psi$ are then computed at each node from the four surrounding cell centers with the same discrete operator (Figure~\ref{fig:csf_stencil}a), and the capillary force at the node is $\mathrm{We}^{-1}\kb\,\nabla_h \Psi$.

Using the same operator for $p$ and $\Psi$ is what balances the force.
For an interface of uniform computed curvature $\kb = \kappa_0$, the discrete momentum equation at rest, $\nabla_h p = \mathrm{We}^{-1}\kappa_0 \nabla_h \Psi$, is satisfied exactly by $p = \mathrm{We}^{-1}\kappa_0 \Psi$, so the capillary force generates no flow, and the pressure jump is $\kappa_0/\mathrm{We}$ whatever the ratio of $\varepsilon$ to the cell size, because $\Psi$ goes exactly from $0$ to $1$.
This is the counterpart, on the present moving staggered mesh, of the balanced-force property of VOF schemes \cite{Francois2006,Popinet2009}; as there, the remaining source of spurious currents is the error of the computed curvature.
This property and the magnitude of the residual spurious currents are tested on a static spherical drop, together with damped quadrupole oscillations, in Section~\ref{sec:drop}.

\subsection{Boundary conditions}
\label{sec:bcs}

Let $\mathbf{m}$ be the outward unit normal to the boundary of the physical domain and $\mathbf{t}$ the unit tangent.
Each side of the unit square is mapped onto one side of the physical domain, whose position is fixed ($F = 0$ on the axis, $F = L_r$ or $G$ constant on the other sides), and the nodes slide along it according to the one-dimensional Winslow equation $\partial_s(\chi\,\partial_s X) = 0$, where $s \in \{\eta, \xi\}$ is the coordinate along the side and $X \in \{F, G\}$ the free physical coordinate.
Since $\chi \simeq 1$ away from the interface, the nodes are distributed uniformly along the boundary except where the interface meets it.
Four types of conditions are used, written with $\mathbf{m}$ and $\mathbf{t}$ so that the same condition applies to any side:
(a) on the axis of symmetry, $u = 0$, $\mathbf{m}\cdot\nabla w = \mathbf{m}\cdot\nabla C = 0$, and the mesh lines are orthogonal to the axis, $G_\eta = 0$;
(b) on a free-slip boundary, $\mathbf{v}\cdot\mathbf{m} = 0$, $\mathbf{t}\cdot(\nabla\mathbf{v} + \nabla\mathbf{v}^{\top})\cdot\mathbf{m} = 0$ and $\mathbf{m}\cdot\nabla C = 0$;
(c) on an open boundary, either the normal stress vanishes and $C$ and the tangential velocity $\mathbf{t}\cdot\mathbf{v}$ are set by the outer flow, or, at an outlet far from the region of interest, the normal derivatives vanish, $\mathbf{m}\cdot\nabla\mathbf{v} = \mathbf{m}\cdot\nabla C = 0$;
(d) on a solid wall, $\mathbf{v} = \mathbf{0}$ and, where the interface is attached to the edge of the wall at $r = 1$, the contact line is pinned by prescribing for example
\begin{equation}
    C = \frac{1}{2} - \frac{1}{2}\tanh\!\left[ \frac{c_w\,(r - 1)}{2\sqrt{2}\,\varepsilon} \right],
    \label{eq:pin}
\end{equation}
which places the contour $C = 0.5$ pinned at $r = 1$.
The factor $c_w \in [0.2, 1]$ is the cosine of the angle between the interface and the wall normal, computed at the previous time step from the average of $-n_r$ over the first row of interior nodes weighted with $C(1 - C)$; it makes the wall profile consistent with an interface that leaves the edge at an angle, $c_w = 1$ corresponding to an interface perpendicular to the wall.
On all boundaries $\mathbf{m}\cdot\nabla\kb = 0$ and $\mathbf{m}\cdot\nabla_{rz}\chi = 0$ for the monitor weights.
When the domain is closed, the pressure level is fixed by setting $p = 0$ at one cell in the gas; no other condition is needed for $p$, which lives at the cell centers.
The conditions used in each problem are given with the problem in Section~\ref{sec:results}.

\subsection{Discretization and solution procedure}
\label{sec:solver}

Unless stated otherwise, all computations use the density and viscosity ratios $\rho_2 = 10^{-3}$ and $\mu_2 = 10^{-2}$.
All runs use $\lambda_{\mathrm{pf}} = 142.857$ ($\mathrm{Pe}\,\mathrm{Cn}^2 = 0.007$) except PDd3 (Section~\ref{sec:pendant_drop}), which uses $\lambda_{\mathrm{pf}} = 257$ ($\mathrm{Pe}\,\mathrm{Cn}^2 \approx 0.0039$); both lie within the range $100$--$333$ ($\mathrm{Pe}\,\mathrm{Cn}^2 \in [0.003, 0.01]$) recommended in \cite{Chen2026}.
In PDd3, where a long viscous thread is stretched at $\varepsilon = 0.005$, $\lambda_{\mathrm{pf}}$ is increased so that the sharpening speed $M/\varepsilon = \lambda_{\mathrm{pf}}\varepsilon \approx 1.3$ remains of order one and prevents broadening of the diffuse profile.
For the isotropic meshes of Section~\ref{sec:results} ($\alpha_C = 8, 12, 22$ for $L_r = 2$ in the liquid bridge, and $\alpha_C = 18, 20$ for the wider $L_r = 3$ domain in the pendant drop and steady jet), the measured ratios are $\varepsilon/\Delta n_{\min} = 1.76, 1.38, 1.66, 1.71$ and $3.33$, respectively; the monitor parameters of each run are listed with each problem.

All unknowns except $p$ and $\Psi$ are defined at the $n_\eta \times n_\xi$ nodes of the computational mesh, with $n_\eta = 1 + 1/\Delta\eta$ nodes across the domain and $n_\xi = 1 + 1/\Delta\xi$ along it; $p$ and $\Psi$ are defined at the $(n_\eta - 1) \times (n_\xi - 1)$ cell centers.
Diffusive terms, pressure and $\Psi$ gradients and metric terms are discretized with second-order centered differences; the convection of momentum with third-order upwind differences; and the convection of $C$ with a third-order upwind scheme limited with the total variation diminishing (TVD) limiter of van Leer \cite{vanLeer1974}.
The scheme does not bound $C$ strictly: in the runs of Section~\ref{sec:results} for which the time histories were examined, $C$ stayed within $[-0.04, 1.04]$.
With the velocity at the nodes and the pressure at the cell centers, the arrangement is that of the $Q_1$--$P_0$ element pair, which admits a checkerboard pressure mode.
This mode is suppressed by a fourth-order pressure stabilization in the spirit of Rhie and Chow \cite{RhieChow1983}: the term $\ehg\,\Delta\eta^2 \Delta\xi^2\,\partial^4 p/(\partial\eta^2 \partial\xi^2)$ with $\ehg = 10^{-5}$ is added to the continuity equation \eqref{eq:continuity_gen}; it vanishes for pressure fields that vary in one computational direction only.

Equation~\eqref{eq:allen_cahn} is discretized in the advective form $\partial_t C + (\mathbf{v} - \mathbf{v}_m)\cdot\nabla C$.
To conserve liquid volume to machine precision in the transient runs, the correction $\lambda_V\,[C(1 - C)]^2$ is added to $C$ after each accepted time step (the only operation performed outside the Newton system), with $\lambda_V$ chosen to recover the initial volume; it vanishes in the bulk, is not applied on the walls, and never exceeds $3 \times 10^{-5}$ in relative volume per step.
No post-step correction is used in the steady computations of Section~\ref{sec:steady_jet}, where the phase-field diffusion operator is discretized in the conservative metric form of Appendix~\ref{app:implementation}.

Transient runs use the second-order backward differentiation formula with variable step (BDF2).
At each step the residuals of all the equations---momentum, continuity, phase field, curvature, monitors and mesh---are driven to zero together by Newton iterations with the analytical Jacobian, generated symbolically and compiled as in JAM \cite{Herrada2016,Herrada2025}.
With the directional monitors the full system comprises twelve nodal fields and two cell-centered ones ($\Psi$ and $p$); the isotropic monitor uses one weight field instead of two, and the steady jet adds $(A_\eta, A_\xi)$ (Appendix~\ref{app:implementation}).
The auxiliary algebraic fields are $K_r$, $K_z$ and $\Psi$ (Section~\ref{sec:csf}), $Q_\eta$ and $Q_\xi$ (Appendix~\ref{app:implementation}) and, in the steady jet, $A_\eta$ and $A_\xi$. The block of the Jacobian that relates them to their own defining equations is a permutation matrix, so they are eliminated exactly by Schur complement before the linear solve, leaving $8$ reduced fields with the isotropic monitor and $9$ with the directional monitors.
In the transient runs the reduced linear system is solved by the generalized minimal residual method (GMRES) \cite{Saad1986} preconditioned with a sparse LU factorization of the reduced Jacobian, which is reused for up to $10$ time steps while the step size stays within a factor of about $1.5$ of that of the factorization and GMRES converges in at most $8$ iterations.
The Newton iteration is stopped when the increments or, from the second iteration on, the residuals fall below $10^{-4}$ ($10^{-5}$ in the drop benchmark of Section~\ref{sec:drop}), and the linear systems are solved iteratively, so it is an inexact Newton method.
The step size is chosen from an estimate of the local truncation error obtained by comparing the BDF2 solution with the quadratic extrapolation of the three previous levels, in the maximum norm and separately for $C$, $(u, w)$ and $(F, G)$: the step grows below $5 \times 10^{-5}$, is kept up to $2.5 \times 10^{-4}$, is reduced above that and is rejected above $10^{-3}$, with $\Delta t_{\max} = 0.02$ in the bridge and drop runs and $0.06$ in the pendant drop.
No stability limit related to the capillary time scale or to the Courant number is imposed.

Dropping the time derivatives, or equivalently taking a single time step with a very large $\Delta t$, turns the same system into the steady problem $\mathbf{F}_{\mathrm{st}}(\mathbf{x}_0) = \mathbf{0}$, which is solved with the same Jacobian (via direct sparse LU factorization of the Schur-reduced system to a tolerance of $10^{-6}$ on both increments and residuals) and continued in a parameter (Section~\ref{sec:steady_jet}).
Because this steady solution comes with the full analytical Jacobian of the discrete equations, its global linear stability can be analyzed with the technique of JAM \cite{Herrada2016}: perturbations proportional to $\mathrm{e}^{-\mathrm{i}\omega t}$, with $\omega = \omega_r + \mathrm{i}\omega_i$ and $\omega_i > 0$ for growth, lead to a generalized eigenvalue problem built from the Schur-reduced Jacobian, here including the perturbations of the mesh.

\section{Results}
\label{sec:results}

\subsection{Liquid bridge: primary and secondary pinch-off}
\label{sec:liquid_bridge}

The first problem is the breakup of an axisymmetric liquid bridge held between two coaxial disks of radius $R_0$ without gravity ($\mathrm{Bo} = 0$).
The bridge has slenderness $\Lambda = L_z = 12$ and is enclosed by a coaxial free-slip boundary at $r = L_r = 2$; $\mathrm{Oh} = 0.05$ ($\mathrm{Re} = 20$).
The fluid starts from rest with the interface
\begin{equation}
    r_{\mathrm{int}}(z, 0) = 1 + A_0 \sin\!\left(\frac{2\pi z}{L_z}\right), \qquad A_0 = 0.10,
    \label{eq:bridge_init}
\end{equation}
which leads to a larger bulb on the left, a smaller one on the right and a ligament between them.
The ligament pinches first at its left end ($z \approx 5.7$) and then at its right end ($z \approx 9.3$), releasing a satellite drop.
The contact lines are pinned at the disk edges with the condition \eqref{eq:pin}.

The isotropic monitor \eqref{eq:winslow_iso} is used.
Three runs are compared (Table~\ref{tab:liquid_bridge_cases}), with $\varepsilon = 0.018$, $0.009$ and $0.005$ on meshes of $10\,845$, $15\,351$ and $24\,461$ nodes, keeping the default $\lambda_{\mathrm{pf}} = 142.857$ and increasing $\alpha_C$ according to Eq.~\eqref{eq:alpha_rule} so that $\varepsilon/\Delta n_{\min} \approx 1.4$--$1.8$.

\begin{table}[htbp]
    \centering
    \caption{Runs of the liquid bridge ($\Lambda = 12$, $L_r = 2$, $\mathrm{Oh} = 0.05$, $\mathrm{Bo} = 0$, $A_0 = 0.10$). All use the isotropic monitor \eqref{eq:winslow_iso}.}
    \label{tab:liquid_bridge_cases}
    \vspace{4pt}
    \footnotesize
    \setlength{\tabcolsep}{6pt}
    \begin{tabular}{@{}lcccccc@{}}
        \toprule
        Run & $n_\eta \times n_\xi$ & Nodes & $\varepsilon$ & $\lambda_{\mathrm{pf}}$ & $M = \lambda_{\mathrm{pf}}\varepsilon^2$ & $\alpha_C$ / $(\ell_\eta, \ell_\xi)$ \\
        \midrule
        LB1 & $45 \times 241$ & $10\,845$ & $0.018$ & $142.857$ & $4.629 \times 10^{-2}$ & $8$ / $(2.5, 3.5)$ \\
        LB2 & $51 \times 301$ & $15\,351$ & $0.009$ & $142.857$ & $1.157 \times 10^{-2}$ & $12$ / $(2.5, 3.5)$ \\
        LB3 & $61 \times 401$ & $24\,461$ & $0.005$ & $142.857$ & $3.571 \times 10^{-3}$ & $22$ / $(2.5, 3.5)$ \\
        \bottomrule
    \end{tabular}
\end{table}

\begin{figure}[htbp]
    \centering
    \includegraphics[width=0.82\textwidth]{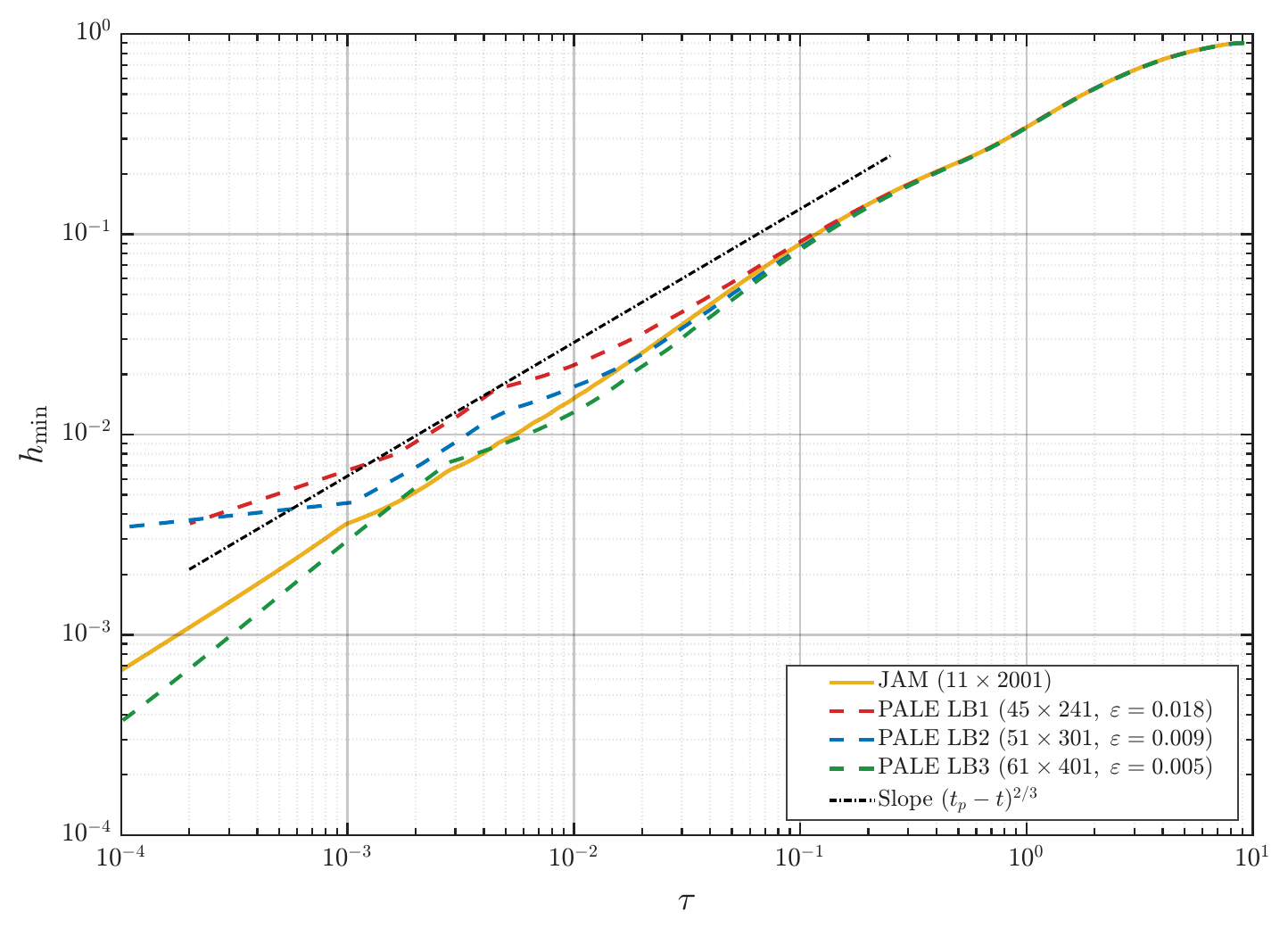}
    \caption{Liquid bridge ($\mathrm{Oh} = 0.05$, $\Lambda = 12$): minimum neck radius $h_{\min}$ against the time to primary pinch-off $\tau = t_p - t$, with $t_p$ extrapolated for each curve as described in the text. JAM ($11 \times 2001$) and PALE runs LB1--LB3 of Table~\ref{tab:liquid_bridge_cases}. The dash-dotted line, $0.62\,\tau^{2/3}$, indicates the slope $2/3$ only.}
    \label{fig:bridge_hmin}
\end{figure}

Up to the primary pinch-off the reference is a single-phase (liquid-only) boundary-fitted JAM computation \cite{Herrada2016} on an $11 \times 2001$ mesh, with the contact lines pinned geometrically at the disk edges ($r = 1$ at $z = 0$ and $z = \Lambda$).
After it, the reference is a Basilisk computation described below.
The evolution of the minimum neck radius is plotted against the time to pinch-off, $\tau = t_p - t$.
For each curve, $t_p$ is obtained by extrapolating $h_{\min}^{3/2}(t)$ linearly to zero, that is, by assuming the inertial law $h_{\min} \propto \tau^{2/3}$ \cite{Day1998,Eggers2008} over a window: the last ten computed points for JAM and the range $2\varepsilon \le h_{\min} \le 6.5\varepsilon$ for PALE.
This definition imposes the $2/3$ law on each PALE curve inside its own window, so Figure~\ref{fig:bridge_hmin} compares the curves with JAM outside that window rather than testing the exponent independently.
The characteristic times are listed in Table~\ref{tab:bridge_times}.

\begin{table}[htbp]
    \centering
    \caption{Liquid bridge: times at which the minimum neck radius of the primary neck reaches $0.1$ and $0.02$, their difference, the pinch-off time $t_p$ used in Figure~\ref{fig:bridge_hmin}, and the time at which the secondary neck reaches $0.02$. Basilisk values are interpolated from the neck history written every $0.02$.}
    \label{tab:bridge_times}
    \vspace{4pt}
    \footnotesize
    \setlength{\tabcolsep}{7pt}
    \begin{tabular}{@{}lccccc@{}}
        \toprule
        & $t(h_{\min} = 0.1)$ & $t(h_{\min} = 0.02)$ & Difference & $t_p$ (extrapolated) & $t(h_{\min,1} = 0.02)$ \\
        \midrule
        JAM ($11 \times 2001$) & $8.982$ & $9.085$ & $0.103$ & $9.099$ & --- \\
        Basilisk ($\mathrm{LEVEL} = 12$) & $9.028$ & $9.132$ & $0.104$ & --- & $9.262$ \\
        PALE LB1 & $8.997$ & $9.104$ & $0.106$ & $9.111$ & --- \\
        PALE LB2 & $9.021$ & $9.132$ & $0.111$ & $9.146$ & $9.256$ \\
        PALE LB3 & $9.061$ & $9.171$ & $0.109$ & $9.189$ & $9.297$ \\
        \bottomrule
    \end{tabular}
\end{table}

Three observations follow from Figure~\ref{fig:bridge_hmin} and Table~\ref{tab:bridge_times}.
First, over $3 \times 10^{-4} \le \tau \le 3 \times 10^{-2}$ the JAM reference follows the inertial $2/3$ slope on average (mean logarithmic slope $0.67$), before approaching the viscous scale $\mathrm{Oh}^2 = 2.5 \times 10^{-3}$ \cite{Eggers2008,Li2016,Castrejon2015}.
Second, the three PALE curves collapse onto JAM until the neck radius falls to about $1.5$--$2.5\varepsilon$, where the two sides of the diffuse layer begin to overlap on the axis; reducing $\varepsilon$ from $0.018$ to $0.005$ shifts this departure to proportionally smaller radii.
Third, the primary pinch-off times agree within $1\%$ of JAM and Basilisk, and the duration of the final thinning from $h_{\min} = 0.1$ to $0.02$ is nearly identical across all computations (Table~\ref{tab:bridge_times}).
The small shift in breakup time as $\varepsilon$ decreases builds up during the slow initial Rayleigh--Plateau growth because keeping $\lambda_{\mathrm{pf}}$ fixed lowers the sharpening speed $\lambda_{\mathrm{pf}}\varepsilon$; an auxiliary test on the LB3 mesh with $\lambda_{\mathrm{pf}}\varepsilon$ matched to that of LB1 brings the breakup time back to within $0.2\%$ of Basilisk.

\begin{figure}[htbp]
    \centering
    \includegraphics[width=0.95\textwidth]{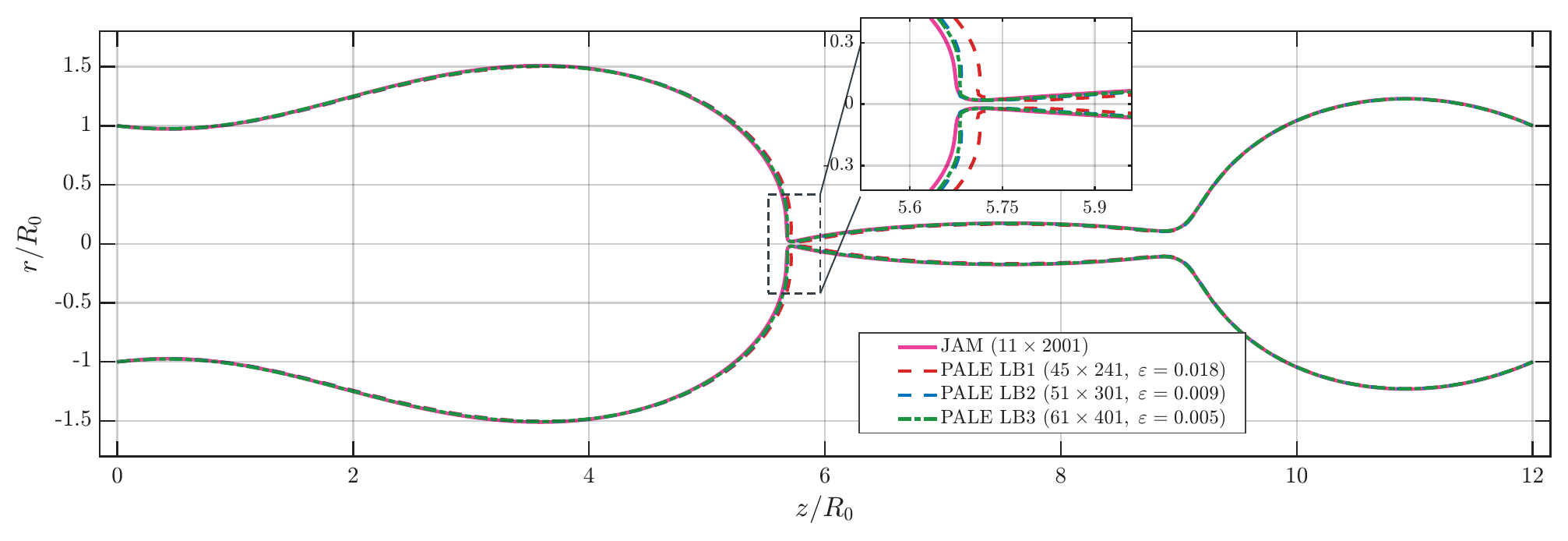}
    \caption{Liquid bridge ($\mathrm{Oh} = 0.05$, $\Lambda = 12$): interface at $h_{\min} \approx 0.02$, just before the primary pinch-off. JAM ($11 \times 2001$) and PALE runs LB1--LB3. Inset: primary neck ($z \approx 5.7$).}
    \label{fig:bridge_shape}
\end{figure}

Figure~\ref{fig:bridge_shape} compares the interface ($C = 0.5$) of the three runs with the JAM profile at $h_{\min} \approx 0.02$.
The three runs reproduce the JAM profile along the whole bridge, including the ligament and the incipient secondary neck.
Only LB1, for which $h_{\min}/\varepsilon \approx 1.1$ at this instant, differs visibly from JAM, at the shoulder of the primary neck (inset); LB2 and LB3 ($h_{\min}/\varepsilon \approx 2.2$ and $4.0$) are indistinguishable from JAM at the scale of the figure.
Since the profiles are compared at equal neck radius, this agreement concerns the shape and is not affected by the differences in time of Table~\ref{tab:bridge_times}.

The fitted JAM computation ends at the primary pinch-off, so the later evolution is compared with a Basilisk \cite{Popinet2009,Basilisk} computation of the same problem.
The maximum refinement is $\mathrm{LEVEL} = 12$, that is, a minimum cell size $L_z/2^{12} \approx 2.93 \times 10^{-3}$, or about $7$ cells in a neck radius of $0.02$.
To verify grid convergence of this reference across breakup, the Basilisk simulation was also run at $\mathrm{LEVEL} = 11$.
The two levels give the same times for the two necks, to within the resolution of the neck history, and indistinguishable profiles, including at the recoiling tip, so the resolution of the Basilisk reference is sufficient for this comparison; the times at $\mathrm{LEVEL} = 12$ are those of Table~\ref{tab:bridge_times}.
The PALE runs LB2 and LB3 are simply continued: the neck closes, the two interfaces separate and the ligament recoils, with the same mesh, the same equations and $J > 0$ throughout.
LB1 was also continued (Table~\ref{tab:stats}), but a neck radius of $0.02$ is then only $1.1\varepsilon$, so it is left out of the comparison.

\begin{figure}[htbp]
    \centering
    \includegraphics[width=0.95\textwidth]{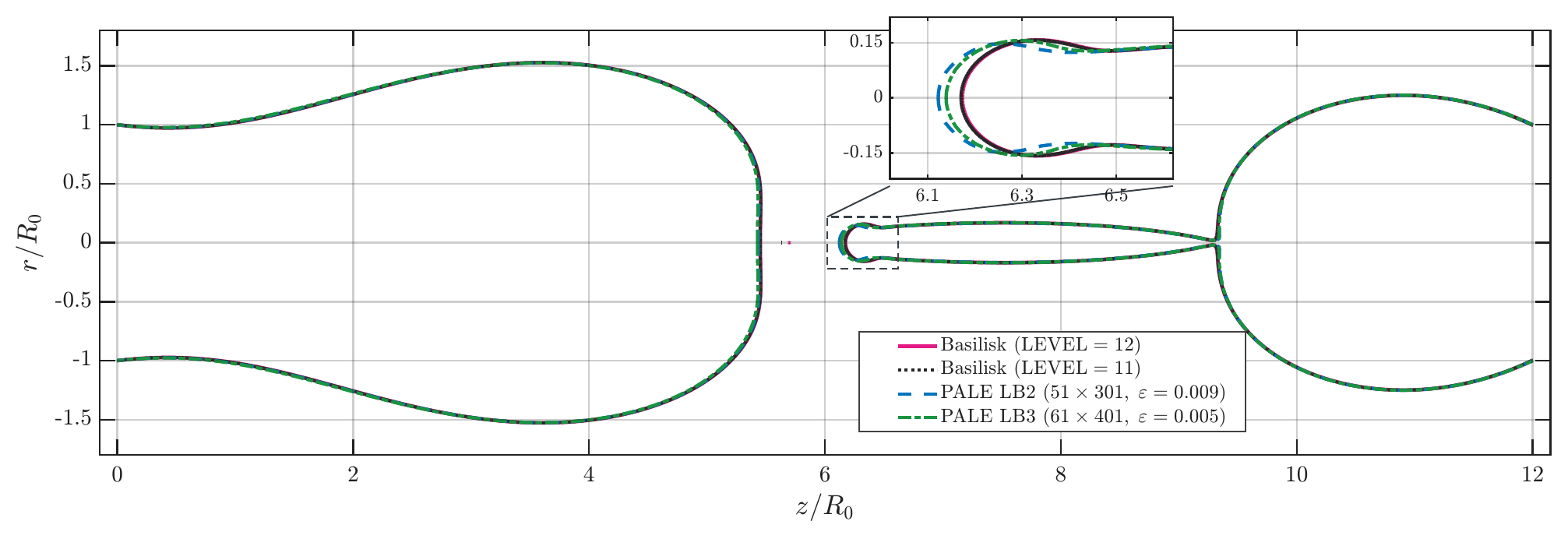}
    \caption{Liquid bridge after the primary pinch-off: interface when the secondary neck radius is $h_{\min,1} = 0.02$. Basilisk ($\mathrm{LEVEL} = 11$ and $12$) and PALE runs LB2 and LB3. Inset: recoiling tip of the ligament ($z \approx 6.1$--$6.6$).}
    \label{fig:bridge_shape_2nd}
\end{figure}

Figure~\ref{fig:bridge_shape_2nd} compares the profiles when the secondary neck radius reaches $h_{\min} = 0.02$, just before the satellite detaches.
All four profiles agree along the left bulb ($z \lesssim 5.45$), the body of the ligament, the secondary neck at $z \approx 9.3$ and the right bulb.
The difference is at the recoiling tip of the ligament ($z \approx 6.1$--$6.6$, inset), where the agreement between Basilisk at $\mathrm{LEVEL} = 11$ and $12$ shows that the discrepancy is not due to the resolution of the reference but to the finite thickness of the diffuse interface: in LB2 the tip lags behind Basilisk and its bulbous end is smaller, whereas in LB3 both differences are reduced as $\varepsilon$ decreases from $0.009$ to $0.005$.
In time, the PALE secondary neck reaches $h_{\min} = 0.02$ at $t = 9.256$ in LB2 and $9.297$ in LB3, compared with $9.262$ in the Basilisk reference at $\mathrm{LEVEL} = 12$ (Table~\ref{tab:bridge_times}); the interval between the primary and secondary pinch-off is therefore $0.124$ in LB2 and $0.126$ in LB3, compared with $0.130$ in Basilisk.

\subsection{Pendant drop: finite-thickness effects and anisotropic meshing}
\label{sec:pendant_drop}

The second problem is the detachment of a drop hanging from a circular nozzle of radius $R_0$ under gravity, which stretches a long thread between the nozzle and the drop.
The parameters correspond to $R_0 = 0.8\text{ mm}$, $\rho_l = 970\text{ kg/m}^3$, $\mu_l = 20\text{ mPa\,s}$, $\sigma = 0.02\text{ N/m}$ and $g = 9.8\text{ m/s}^2$, that is, $\mathrm{Oh} = 0.16054$ and $\mathrm{Bo} = 0.304192$.
A closely related dripping case at $\mathrm{Oh} = 0.16$ was studied by Corpart et al.\ \cite{Corpart2025} using JAM and Basilisk down to $R_{\min} = 10^{-3}$.
Here we compute the sharp-interface references directly: a single-phase boundary-fitted JAM simulation initialized on a $9 \times 801$ mesh and refined axially to $9 \times 1601$ and $9 \times 4001$ as the neck thins, and two two-phase Basilisk simulations ($\rho_g/\rho_l = 10^{-3}$, $\mu_g/\mu_l = 10^{-2}$) in an $8 \times 8$ box, with a base mesh of $\mathrm{LEVEL} = 9$ and adaptive refinement around the neck up to $\mathrm{LEVEL} = 11$ and $16$.
Adaptive refinement around the neck caps the finest cell at $\mathrm{LEVEL} = 11$ ($L_z/2^{11} \approx 3.9 \times 10^{-3}$) in the first Basilisk run and reaches $\mathrm{LEVEL} = 16$ ($L_z/2^{16} \approx 1.2 \times 10^{-4}$) in the second, using arithmetic viscosity averaging in cut cells as in PALE.

In PALE the domain is $L_z = 8$ long and $L_r = 3$ wide, with $z$ measured downwards from the nozzle plane.
The contact line is pinned at the nozzle edge ($z = 0$, $r = 1$) with the condition \eqref{eq:pin}; the outer boundary $r = L_r$ is free-slip and the bottom boundary $z = L_z$ is an open, traction-free outflow (whereas the Basilisk box imposes no-slip on $z = 8$ and zero normal derivatives of the velocity and the pressure on $r = 8$).
All computations start from rest with the static Young--Laplace equilibrium shape of a drop pinned at the nozzle edge, computed for a slightly smaller Bond number, $0.995\,\mathrm{Bo}$.
The gravity applied in the simulations is therefore about $0.5\%$ larger than the equilibrium value, so the drop is no longer in equilibrium and detaches.

Table~\ref{tab:pendant_drop_cases} lists the four PALE runs: one with the isotropic monitor (PDi) and three with the directional monitors \eqref{eq:winslow_aniso_eta}--\eqref{eq:winslow_aniso_xi}, labeled NI in the figures (PDd1 on a coarser mesh, PDd2 and PDd3).
PDd3 has $\varepsilon = 0.005$ on the same $61 \times 601$ mesh as PDd2, with stronger concentration ($\alpha_\eta$ from $30$ to $45$, $\alpha_\xi$ from $22$ to $25$), shorter smoothing lengths and $\lambda_{\mathrm{pf}} = 257$ instead of $142.857$ (keeping $\lambda_{\mathrm{pf}}\varepsilon \approx 1.3$ within the $[100, 333]$ range of Section~\ref{sec:solver} under prolonged filament stretching).

\begin{table}[htbp]
    \centering
    \caption{Runs of the pendant drop ($\mathrm{Oh} = 0.16054$, $\mathrm{Bo} = 0.304192$, $L_z = 8$, $L_r = 3$). I: isotropic monitor \eqref{eq:winslow_iso}; NI: directional monitors \eqref{eq:winslow_aniso_eta}--\eqref{eq:winslow_aniso_xi}.}
    \label{tab:pendant_drop_cases}
    \vspace{4pt}
    \footnotesize
    \setlength{\tabcolsep}{4pt}
    \begin{tabular}{@{}lcccccccc@{}}
        \toprule
        Run & Monitor & $n_\eta \times n_\xi$ & $\varepsilon$ & $\lambda_{\mathrm{pf}}$ & $M = \lambda_{\mathrm{pf}}\varepsilon^2$ & $\alpha_C$ or $(\alpha_\eta, \alpha_\xi)$ & $(c_{\mathrm{iso},\eta}, c_{\mathrm{iso},\xi})$ & $(\ell_\eta, \ell_\xi)$ \\
        \midrule
        PDd1 & NI & $51 \times 501$ & $0.009$ & $142.857$ & $1.157 \times 10^{-2}$ & $(30, 22)$ & $(0.5, 0.65)$ & $(2.2, 3.2)$ \\
        PDi  & I  & $61 \times 601$ & $0.009$ & $142.857$ & $1.157 \times 10^{-2}$ & $18$ & --- & $(2.5, 3.5)$ \\
        PDd2  & NI & $61 \times 601$ & $0.009$ & $142.857$ & $1.157 \times 10^{-2}$ & $(30, 22)$ & $(0.5, 0.65)$ & $(2.2, 3.2)$ \\
        PDd3  & NI & $61 \times 601$ & $0.005$ & $257$ & $6.425 \times 10^{-3}$ & $(45, 25)$ & $(0.5, 0.65)$ & $(1.8, 2.8)$ \\
        \bottomrule
    \end{tabular}
\end{table}

\begin{figure}[htbp]
    \centering
    \includegraphics[width=\textwidth]{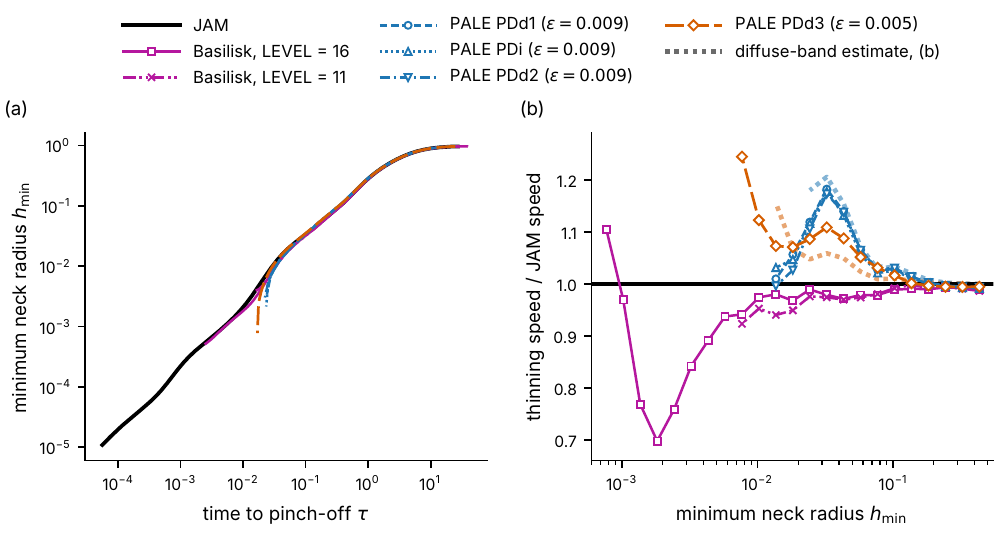}
    \caption{Pendant drop ($\mathrm{Oh} = 0.16054$, $\mathrm{Bo} = 0.304192$): JAM, Basilisk ($\mathrm{LEVEL} = 16$ and $11$) and the PALE runs of Table~\ref{tab:pendant_drop_cases}. (a) Minimum neck radius $h_{\min}$ against the time to pinch-off $\tau$. (b) Thinning speed $-\mathrm{d}h_{\min}/\mathrm{d}t$ divided by that of JAM at the same neck radius; each point is the mean speed over one eighth of a decade in $h_{\min}$, and intervals with fewer than three stored time steps are omitted. Dotted lines: Eq.~\eqref{eq:thread_band} for $\varepsilon = 0.009$ (blue) and $0.005$ (orange), down to $h_{\min} = 2.5\varepsilon$.}
    \label{fig:pendant_hmin}
\end{figure}

Because the drop starts only $0.5\%$ above the static detachment limit, the slow initial incubation period is sensitive to small differences in the discrete initial balance, whereas once the neck has formed the thinning dynamics forget how long detachment took to start.
Figure~\ref{fig:pendant_hmin} therefore compares the neck evolution without the incubation stage in two ways: panel~(a) plots $h_{\min}$ against the time to pinch-off $\tau = t_p - t$, with $t_p$ extrapolated linearly from the resolved thinning range ahead of diffuse-layer overlap ($h_{\min} \ge 2\varepsilon$ in PALE), and panel~(b) plots the local thinning speed $-\mathrm{d}h_{\min}/\mathrm{d}t$ normalized by the JAM speed at the same neck radius, which requires no time origin.

Three conclusions follow from Figure~\ref{fig:pendant_hmin}.
First, single-phase JAM and two-phase Basilisk agree closely over the range of radii resolved by PALE (departing at $\mathrm{LEVEL} = 11$ only once fewer than five cells remain across the neck), confirming that the outer gas has little influence on the thinning.

Second, the PALE neck thins at the speed of the references while $h_{\min} \gg \varepsilon$, and faster than them as $h_{\min}$ approaches the thickness of the diffuse layer.
Much of this acceleration is geometric: around a cylinder the outer half of the diffuse band has a larger cross-section than the inner half, so a thread whose contour $C = 0.5$ has radius $h$ carries the liquid of a sharp thread of larger effective radius $R_s = \bigl(h^2 + \tfrac{2}{3}\pi^2\varepsilon^2\bigr)^{1/2}$ (see Section~\ref{sec:steady_jet}).
If $R_s$ thins according to the sharp-interface speed $V_{\mathrm{s}}(R_s)$, differentiating $R_s(h)$ yields the contour speed
\begin{equation}
    -\frac{\mathrm{d}h}{\mathrm{d}t} = \frac{R_s}{h}\, V_{\mathrm{s}}(R_s), \qquad R_s = \left( h^2 + \frac{2\pi^2}{3}\,\varepsilon^2 \right)^{1/2},
    \label{eq:thread_band}
\end{equation}
which exceeds $V_{\mathrm{s}}$ as $h/\varepsilon$ decreases.
In Figure~\ref{fig:pendant_hmin}(b), the three runs with $\varepsilon = 0.009$ collapse onto a single curve despite using two meshes and both monitors, matching JAM down to $h_{\min} \approx 0.08$ and following the parameter-free estimate \eqref{eq:thread_band} (dotted blue line) down to $h_{\min} \approx 3.5\varepsilon$; halving the thickness to $\varepsilon = 0.005$ (PDd3) shifts this departure toward smaller radii (dotted orange line).

Third, once $h_{\min} \lesssim 2\varepsilon$ the two sides of the diffuse layer overlap on the axis and the contour $C = 0.5$ closes earlier than a sharp neck (appearing as the final drop-off in Figure~\ref{fig:pendant_hmin}a).
Unlike the slender quasi-equilibrium thread assumed in Eq.~\eqref{eq:thread_band}, the short neck of the liquid bridge (Section~\ref{sec:liquid_bridge}) thins at a speed comparable to $\lambda_{\mathrm{pf}}\varepsilon$ and lags slightly behind the sharp reference, so the finite-thickness behavior at $h_{\min} \sim \varepsilon$ depends on the flow regime.

\begin{figure}[htbp]
    \centering
    \includegraphics[width=0.95\textwidth]{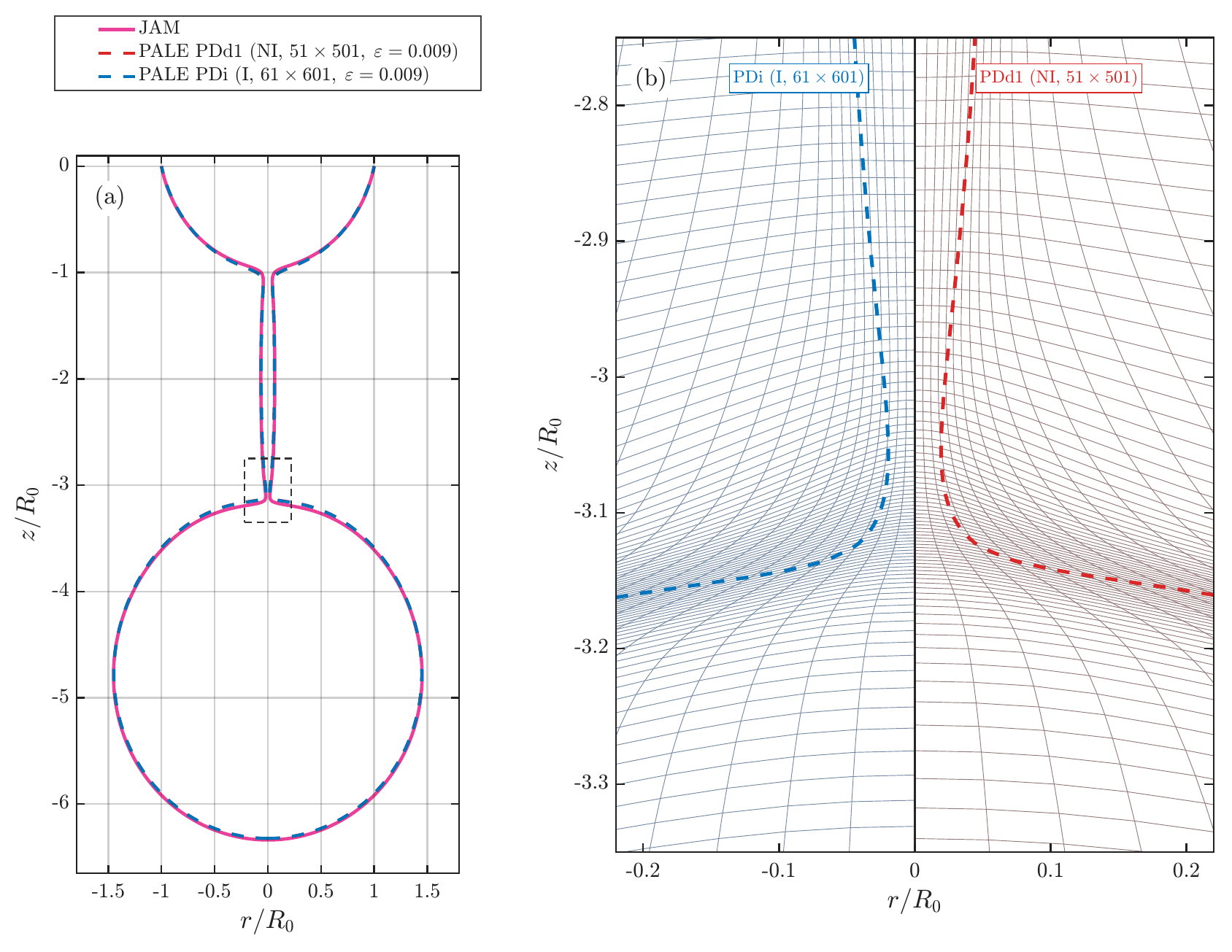}
    \caption{Pendant drop at $h_{\min} = 0.02$ ($\mathrm{Oh} = 0.161$, $\mathrm{Bo} = 0.304$), drawn with the nozzle at the top (the vertical axis is $-z$): (a) interface computed with JAM, PALE PDd1 (directional monitors, $51 \times 501$) and PALE PDi (isotropic monitor, $61 \times 601$), both with $\varepsilon = 0.009$; (b) meshes around the neck, PDi on the left and PDd1 on the right.}
    \label{fig:pendant_iso_vs_ni}
\end{figure}

The choice of monitor changes the cost, not the accuracy.
The directional monitors concentrate the radial lines across the thread without concentrating the axial ones along it, and give the same result as the isotropic monitor with $30\%$ fewer nodes (Figure~\ref{fig:pendant_iso_vs_ni}); in exchange, they add one weight field and three free parameters, and their saving relies on the interface being mostly aligned with the mesh lines, as along a slender thread.
The isotropic monitor is simpler and independent of the orientation of the interface, which makes it the natural choice when the interface has no dominant direction, as in the oscillating drop or at the recoiling tips after pinch-off.

Figure~\ref{fig:pendant_iso_vs_ni}(a) compares the profiles at $h_{\min} = 0.02$ computed with JAM, with the directional monitors on the coarser mesh (PDd1) and with the isotropic monitor on the finer one (PDi), both with $\varepsilon = 0.009$; Figure~\ref{fig:pendant_iso_vs_ni}(b) shows the two meshes around the neck.
The figures are drawn with the nozzle at the top, so their vertical axis is $-z$.
The two PALE profiles coincide at the scale of the figure along the meniscus, the thread ($1.0 \lesssim z \lesssim 3.1$) and the drop ($3.1 \lesssim z \lesssim 6.3$), although the directional mesh has $30\%$ fewer nodes ($25\,551$ against $36\,661$).

\begin{figure}[htbp]
    \centering
    \includegraphics[width=0.50\textwidth]{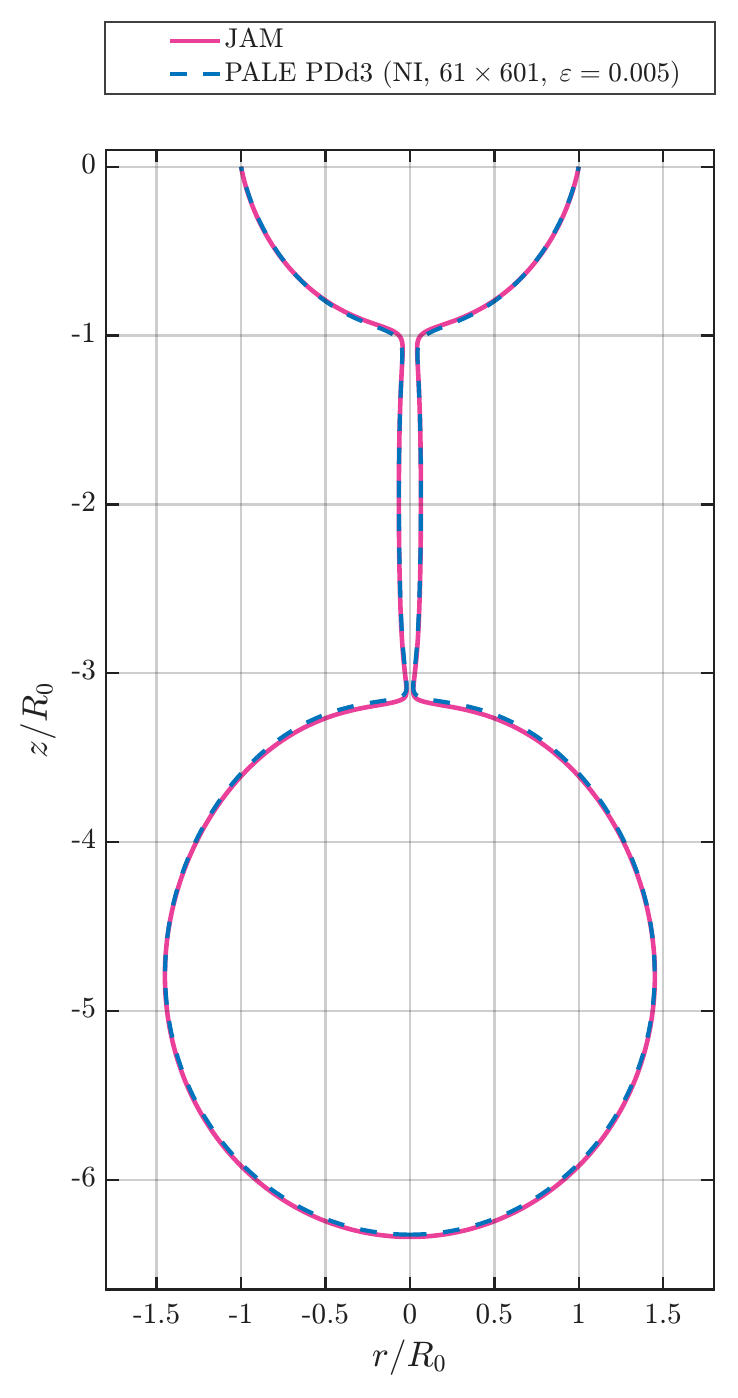}
    \caption{Pendant drop at $h_{\min} = 0.02$ ($\mathrm{Oh} = 0.161$, $\mathrm{Bo} = 0.304$): interface computed with JAM and with PALE PDd3 (directional monitors, $61 \times 601$, $\varepsilon = 0.005$).}
    \label{fig:pendant_good_shape}
\end{figure}

Both PALE profiles differ slightly from the JAM profile, most visibly at the top of the drop ($z \approx 3.2$).
The profiles are compared at equal neck radius, so a neck that has thinned faster appears as a different position of the drop: at $h_{\min} = 0.02 \approx 2.2\varepsilon$ the PALE neck has already gone through the range where its speed exceeds that of the references (Figure~\ref{fig:pendant_hmin}b). The difference is the same on the two meshes, so it is not an effect of the mesh.
Figure~\ref{fig:pendant_good_shape} shows the profile of PDd3 at the same neck radius, which is now $4\varepsilon$: it coincides with the JAM profile at the scale of the figure, along the thread and at the top of the drop.

\subsection{Steady gravitational jet: base flow and global linear stability}
\label{sec:steady_jet}

The third problem illustrates the steady mode of Section~\ref{sec:solver}.
The reference for both the steady jet and its stability is the single-phase (liquid only) solution computed with JAM \cite{Herrada2016} on an $11 \times 501$ mesh.
A liquid jet issues downwards from a nozzle of radius $R_0$ into the gas and is stretched by gravity; with the inertial scales of Section~\ref{sec:pale_formulation}, the parameters are $\mathrm{Re} = 3$, $\mathrm{We} = 0.1$ and $\mathrm{Fr} = 1$.
The domain is $0 \le z \le L_z = 50$, $0 \le r \le L_r = 3$.
At the nozzle exit ($z = 0$) the contact line is pinned at $r = 1$ with the condition \eqref{eq:pin} and the velocity is $w = 2(1 - r^2)$, $u = 0$ for $r \le 1$, going smoothly to zero in the gas.
The far-field boundary $r = L_r$ and the outlet $z = L_z$ are open boundaries of type (c) in Section~\ref{sec:bcs}: the first is traction-free with $C = 0$ and $w = 0$, and the second has zero normal derivatives.
The isotropic monitor is used with $\alpha_C = 20$ and smoothing lengths $(\ell_\eta, \ell_\xi) = (2.0, 3.0)$ cells on a $51 \times 501$ mesh, with $\lambda_{\mathrm{pf}} = 1/0.007 \approx 142.857$ (in units of $U/R_0$), for $\varepsilon = 0.02$ and $0.03$. The curvature smoothing and the pressure stabilization use the same parameters as in all the computations (Sections~\ref{sec:csf} and~\ref{sec:solver}).

The solution is obtained as follows.
The computation is started at $\mathrm{Fr} = 10^4$, where gravity is negligible, from a cylindrical jet with the parabolic velocity profile, and the steady state is obtained by Newton iterations in one BDF step with $\Delta t = 10^{10}$, which is equivalent to solving the steady equations.
The Froude number is then reduced in steps to $\mathrm{Fr} = 1$, each solution being the initial guess of the next.
No transient is computed at any stage, so the procedure does not depend on whether the steady jet is stable.

\begin{figure}[htbp]
    \centering
    \includegraphics[width=0.92\textwidth]{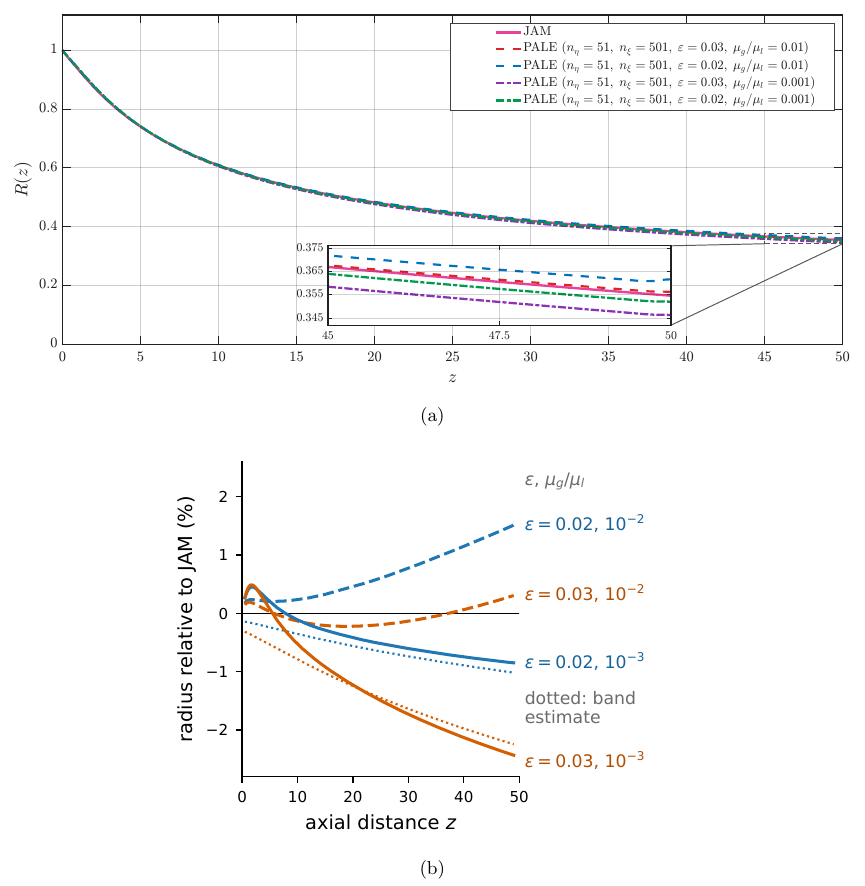}
    \caption{Steady gravitational jet ($\mathrm{Re} = 3$, $\mathrm{We} = 0.1$, $\mathrm{Fr} = 1$; $L_z = 50$, $L_r = 3$). (a) Radius $R(z)$ of the contour $C = 0.5$ computed with PALE in steady mode ($51 \times 501$; $\varepsilon = 0.02$ and $0.03$, each at $\mu_g/\mu_l = 0.01$ and $0.001$) and of the single-phase JAM solution; inset: downstream region $45 \le z \le 50$. (b) Radius of the four PALE solutions relative to the JAM radius, $R/R_{\mathrm{JAM}} - 1$, for $z \le 49$; the labels give $\varepsilon$ and $\mu_g/\mu_l$. Dotted lines: Eq.~\eqref{eq:jet_band} with $R_s$ the JAM radius, for $\varepsilon = 0.02$ and $0.03$.}
    \label{fig:steady_jet}
\end{figure}

Figure~\ref{fig:steady_jet}(a) shows that PALE reproduces the JAM radius along the whole jet.
The differences that remain have two origins, which act in opposite directions and are separated in Figure~\ref{fig:steady_jet}(b).

The first is physical.
PALE computes the outer gas, which the jet drags downwards while its axial velocity vanishes at the outer boundary.
The viscous shear stress that the gas exerts on the interface opposes gravity, so the liquid falls more slowly and, because the flow rate is fixed, the jet is thicker than in the single-phase JAM solution, which has no gas.
This difference increases with the gas viscosity and accumulates downstream; it is a difference between the two problems, not an error of PALE.

The second is geometric and belongs to the diffuse interface; it is the effect already found in the thread of the pendant drop (Section~\ref{sec:pendant_drop}).
What is conserved along the jet is the flow rate of $C$, and around a cylinder the outer half of the diffuse band has a larger cross-section than the inner half, so a band centered on the contour $C = 0.5$ of radius $R$ carries more liquid than a sharp jet of the same radius.
For the equilibrium profile of Section~\ref{sec:pale_formulation} and a velocity that is uniform across the band, the liquid cross-section is $2\pi\int_0^\infty C\,r\,\mathrm{d}r = \pi\bigl(R^2 + \tfrac{2}{3}\pi^2\varepsilon^2\bigr)$, so the contour $C = 0.5$ of a diffuse jet that carries the same flow rate at the same velocity as a sharp jet of radius $R_s$ has the radius
\begin{equation}
    R = R_s \left[ 1 + \frac{2\pi^2}{3} \left( \frac{\varepsilon}{R_s} \right)^{2} \right]^{-1/2} \approx R_s \left[ 1 - \frac{\pi^2}{3} \left( \frac{\varepsilon}{R_s} \right)^{2} \right].
    \label{eq:jet_band}
\end{equation}
The contour $C = 0.5$ therefore lies inside the sharp interface by a relative amount of order $(\varepsilon/R)^2$, which grows as the jet thins and decreases quadratically with $\varepsilon$.
Figure~\ref{fig:steady_jet}(b) separates both effects across the four PALE solutions ($\varepsilon = 0.02, 0.03$ and $\mu_g/\mu_l = 10^{-2}, 10^{-3}$).
At $\mu_g/\mu_l = 10^{-2}$ outer-gas drag thickens the jet downstream (nearly canceling the diffuse-band shift when $\varepsilon = 0.03$), whereas lowering the viscosity ratio to $\mu_g/\mu_l = 10^{-3}$ renders the gas drag negligible: the computed radii then follow the geometric estimate \eqref{eq:jet_band} closely (dotted curves) and converge toward single-phase JAM as $\varepsilon$ decreases (within $0.8\%$ at $\varepsilon = 0.02$).
Repeating the $\varepsilon = 0.02$, $\mu_g/\mu_l = 10^{-2}$ run on a $55 \times 601$ mesh produces no visible change.
Starting from $\mu_g/\mu_l = 10^{-2}$, Newton converged to $\mu_g/\mu_l = 10^{-3}$ in five iterations, so a small viscosity ratio poses no difficulty for the monolithic solver.

\begin{figure}[htbp]
    \centering
    \includegraphics[width=0.6\textwidth]{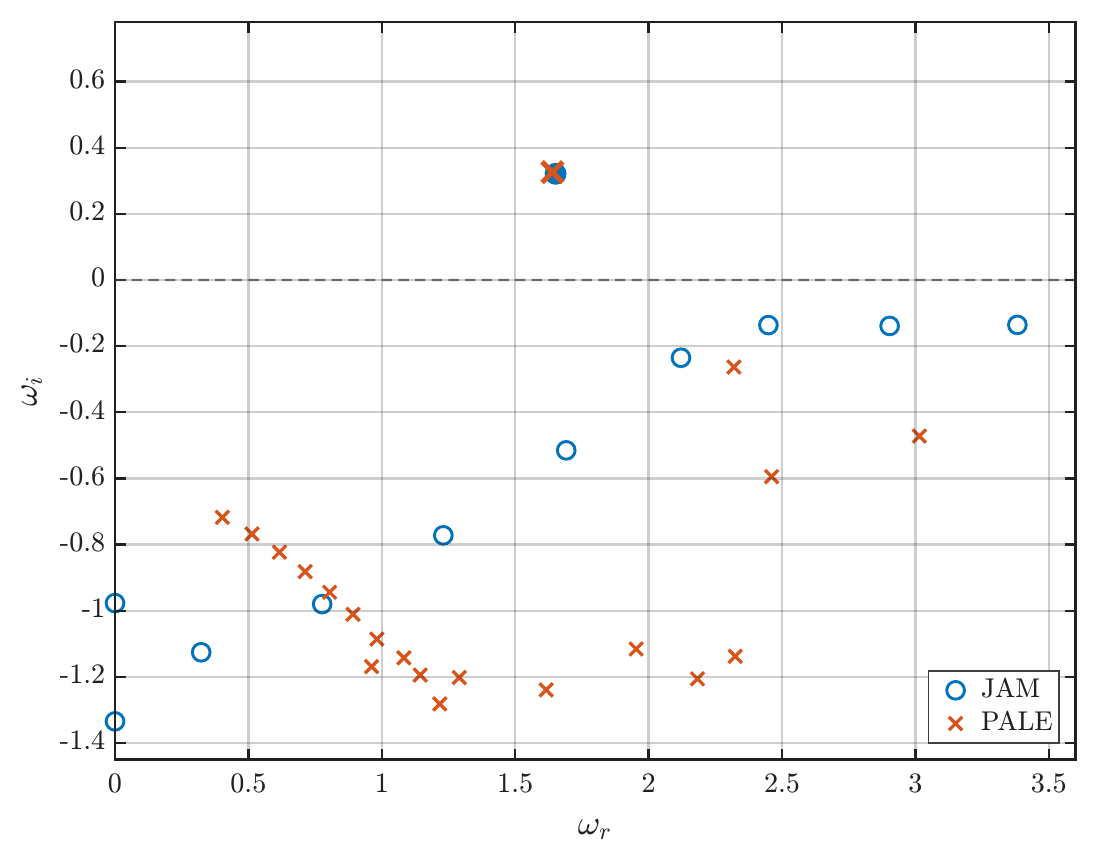}
    \caption{Axisymmetric ($m = 0$) global linear stability spectra of the steady gravitational jet ($\mathrm{Re} = 3$, $\mathrm{We} = 0.1$, $\mathrm{Fr} = 1$, $L_z = 50$) computed with JAM (circles) and PALE (crosses; $\varepsilon = 0.02$, $\mu_g/\mu_l = 10^{-3}$). The most unstable mode of each is drawn larger. The dashed line marks neutral stability ($\omega_i = 0$).}
    \label{fig:jet_stability}
\end{figure}

The axisymmetric ($m = 0$) global stability of the steady jet was computed with JAM and with PALE for $\varepsilon = 0.02$ and $\mu_g/\mu_l = 10^{-3}$, the PALE solution whose base flow is closest to the single-phase one (within $0.9\%$ in radius, Figure~\ref{fig:steady_jet}b), and the two spectra are superposed in Figure~\ref{fig:jet_stability}.
The jet is globally unstable, so this steady state cannot be reached by time marching.
Each spectrum has one unstable mode: $\omega = 1.652 + 0.321\,\mathrm{i}$ in JAM and $\omega = 1.640 + 0.326\,\mathrm{i}$ in PALE. The frequency differs by $0.7\%$ and the growth rate by $1.5\%$, even though PALE retains the gas, the diffuse interface and the mesh perturbations.
This example demonstrates that a global instability can be predicted quantitatively in a steady flow configuration modeled with a diffuse interface.

\subsection{Static and oscillating drop: spurious currents and viscous damping}
\label{sec:drop}

The last problem tests the balance of the capillary force (Section~\ref{sec:csf}) and the capillary--viscous dynamics against linear theory.
A free drop of radius $R_0 = 1$ with $\mathrm{Oh} = 0.05$, $\mathrm{Bo} = 0$, $\rho_2 = 10^{-3}$ and $\mu_2 = 10^{-2}$ is computed in the quadrant $0 \le r, z \le 2.5$.
The plane $z = 0$ and the outer sides are free-slip boundaries, type (b) in Section~\ref{sec:bcs}.
The drop starts from rest with the shape
\begin{equation}
    R(\theta, 0) = 1 + A_0 P_2(\cos\theta), \qquad
    P_2(\cos\theta) = \frac{2z^2 - r^2}{2(r^2 + z^2)},
    \label{eq:drop_init}
\end{equation}
with $A_0 = 0$ for the static drop (SD1) and $A_0 = 0.05$ for the oscillating drops (OD1, OD2), on a $61 \times 61$ mesh with the isotropic monitor ($\alpha_C = 8$, $\ell_\eta = \ell_\xi = 2.5$ cells) and $\lambda_{\mathrm{pf}} = 142.857$ (Table~\ref{tab:drop_results}).
With $\alpha_C = 8$ on this mesh, Eq.~\eqref{eq:alpha_rule} with $c_f = 0.45$ gives $\varepsilon/\Delta n_{\min} \approx 1.7$ for $\varepsilon = 0.015$ and $1.1$ for $\varepsilon = 0.010$, the latter below the range $1.4$--$3.3$ of Section~\ref{sec:lte_mesh}: its effective thickness $2\sqrt{2}\,\varepsilon$ spans about three cells.

\begin{table}[htbp]
    \centering
    \caption{Static and oscillating drop ($61 \times 61$ mesh, $\mathrm{Oh} = 0.05$, $\rho_2 = 10^{-3}$, $\mu_2 = 10^{-2}$, $\alpha_C = 8$, $t_{\mathrm{end}} = 12$): effective radius, final Laplace pressure jump $\Delta p(12)$ and its error relative to $2/R_{\mathrm{eff}}$, peak and final full-drop kinetic energy, and fitted mode-2 angular frequency $\omega_2$, period $T_2$ and damping rate $\beta_2$ for $t \ge 0.5$, compared with the linear two-phase viscous mode \cite{Miller1968,Prosperetti1980} and Lamb's small-viscosity limit \cite{Lamb1932}.}
    \label{tab:drop_results}
    \vspace{4pt}
    \footnotesize
    \setlength{\tabcolsep}{5pt}
    \begin{tabular}{@{}lccccccccc@{}}
        \toprule
        Run / Ref. & $A_0$ & $\varepsilon$ & $R_{\mathrm{eff}}$ & $\Delta p(12)$ & Err.\ vs $2/R_{\mathrm{eff}}$ & $E_k$ (peak / end) & $\omega_2$ & $T_2$ & $\beta_2$ \\
        \midrule
        SD1 & $0$ & $0.010$ & $1.0005$ & $1.9967$ & $-0.11\%$ & $7.43 \times 10^{-6}$ / $3.82 \times 10^{-8}$ & --- & --- & --- \\
        OD1 & $0.05$ & $0.015$ & $1.0019$ & $1.9983$ & $+0.10\%$ & $9.54 \times 10^{-3}$ / $6.00 \times 10^{-5}$ & $2.7703$ & $2.2681$ & $0.2193$ \\
        OD2 & $0.05$ & $0.010$ & $1.0010$ & $1.9957$ & $-0.11\%$ & $9.34 \times 10^{-3}$ / $3.86 \times 10^{-5}$ & $2.7742$ & $2.2648$ & $0.2339$ \\
        \midrule
        Miller--Scriven & $0^+$ & $0$ & $1.0000$ & $2.0000$ & $0\%$ & --- & $2.7941$ & $2.2487$ & $0.2221$ \\
        Lamb ($\mathrm{Oh}\!\to\!0$) & $0^+$ & $0$ & $1.0000$ & $2.0000$ & $0\%$ & --- & $2.8164$ & $2.2309$ & $0.2500$ \\
        \bottomrule
    \end{tabular}
\end{table}

\begin{figure}[htbp]
    \centering
    \includegraphics[width=0.98\textwidth]{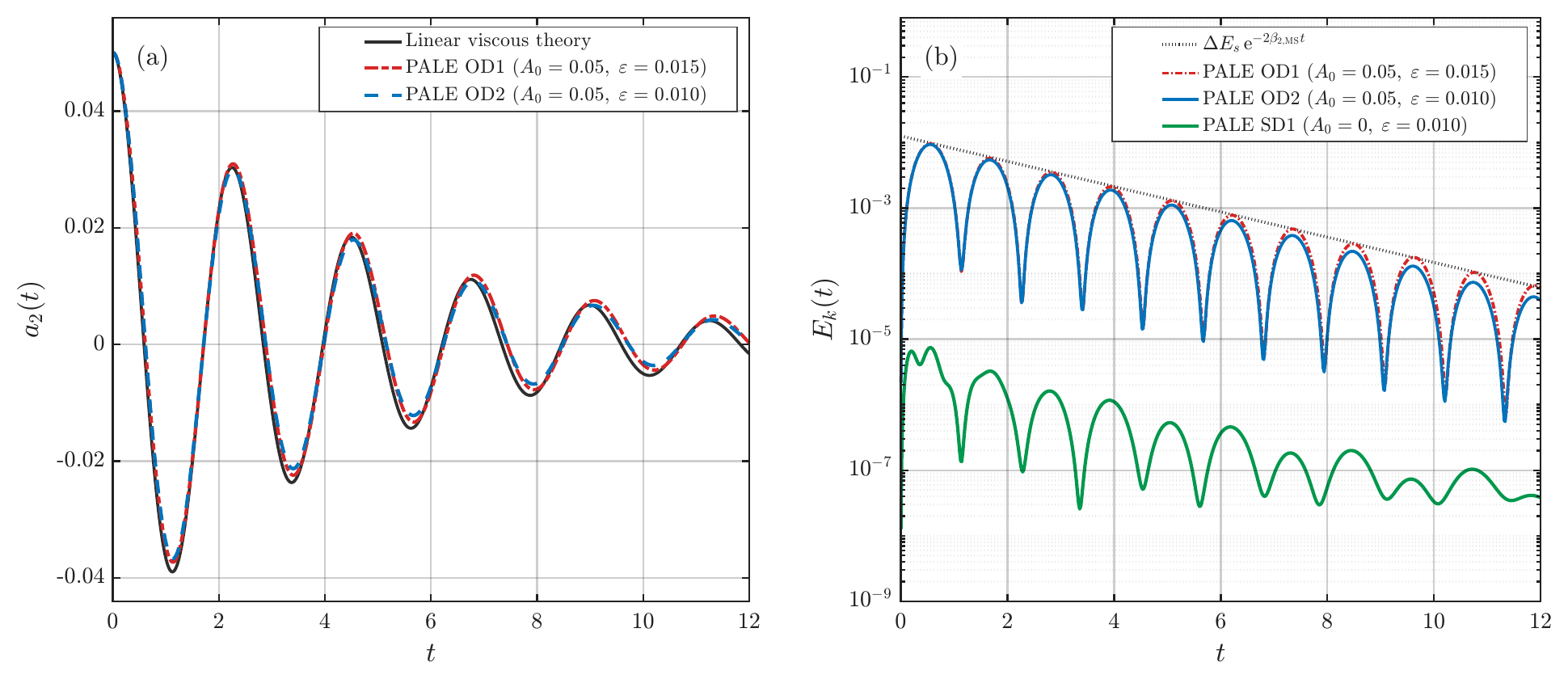}
    \caption{Drop benchmark ($\mathrm{Oh} = 0.05$, $\rho_2 = 10^{-3}$, $\mu_2 = 10^{-2}$, $61 \times 61$ mesh): (a) mode-2 amplitude $a_2(t)$ for PALE OD1 ($\varepsilon = 0.015$), OD2 ($\varepsilon = 0.010$) and the exact linear two-phase viscous mode \cite{Miller1968}; (b) full-drop kinetic energy $E_k(t)$ for OD1, OD2 and the static drop SD1 ($A_0 = 0$, $\varepsilon = 0.010$), together with the theoretical envelope $\Delta E_s\,\mathrm{e}^{-2\beta_{2,\mathrm{MS}} t}$, where $\Delta E_s = \tfrac{8\pi}{5}A_0^2$.}
    \label{fig:drop_osc}
\end{figure}

In the static drop, $C$ stays within $[0, 1]$, and the spurious currents decay to $\mathrm{Ca}_{\mathrm{sp}} = \mathrm{Oh}\max|\mathbf{v}| \sim 10^{-4}$, with a kinetic energy three orders of magnitude below that of the oscillating drop (Figure~\ref{fig:drop_osc}b).
The Laplace pressure jump differs by about $0.1\%$ from $2/R_{\mathrm{eff}}$, where $R_{\mathrm{eff}}$ is the radius of the sphere with the volume of the drop.

The oscillating drops are compared with the linear viscous mode of Miller and Scriven \cite{Miller1968,Prosperetti1980} and with the small-viscosity limit of Lamb \cite{Lamb1932}.
For a drop released from rest the vorticity needs a time of order $\mathrm{Oh}^{-1}$ to diffuse from the interface, so over the first periods the damping rate lies between the two \cite{Prosperetti1980}.
Fitting the mode-2 amplitude $a_2(t)$ (Figure~\ref{fig:drop_osc}a; Table~\ref{tab:drop_results}) recovers the Miller--Scriven frequency within $1\%$ and the damping rate within about $5\%$ (lying between the Miller--Scriven and Lamb values at $\varepsilon = 0.010$), in agreement with the decay of the kinetic energy (Figure~\ref{fig:drop_osc}b).
Even with $\varepsilon \approx \Delta n_{\min}$, PALE balances the capillary force and reproduces the viscous oscillation accurately.

\subsection{Time steps, iterations and computational time}
\label{sec:stats}

Table~\ref{tab:stats} summarizes the transient runs.
A complete evolution up to primary pinch-off takes between about $510$ and $800$ accepted time steps, with fewer than four Newton iterations per step on average.
The median step is at or close to the maximum allowed size ($0.02$ in the bridge and drop, $0.06$ in the pendant drop), and the smallest steps taken are between $1.9 \times 10^{-5}$ and $1.2 \times 10^{-3}$ up to primary pinch-off (dropping to $6.9 \times 10^{-6}$ during post-breakup tip recoil in LB3).
For comparison, the explicit capillary limit \cite{Brackbill1992,Denner2015} on the finest cell of the Basilisk reference of Section~\ref{sec:liquid_bridge} is of order $5 \times 10^{-5}$.

As an indication of computational cost, on an Ubuntu 24.04 workstation equipped with an AMD Ryzen Threadripper PRO 7995WX processor (up to $5.19\text{ GHz}$, $1\text{ TB}$ RAM), the PALE liquid-bridge run with the largest interface thickness ($\varepsilon = 0.018$, $45 \times 241$ mesh) reached the primary pinch-off threshold $h_{\min} = 0.02$ in $1626\text{ s}$ ($27\text{ min}$) and the secondary threshold $h_{\min,1} = 0.02$ in $1941\text{ s}$ ($32\text{ min}$) of pure computation time ($2023\text{ s}$ including checkpoint output, over $580$ accepted steps at $1.8$ Newton iterations per step).
On the same workstation, the Basilisk simulation at $\mathrm{LEVEL} = 11$ (compiled with \texttt{gcc -O2} and executed on $8$ OpenMP cores) required $5586\text{ s}$ (about $1.55\text{ h}$) of wall-clock time.
Although this is not a benchmark at equal resolution ($\Delta n_{\min} \approx 1.0 \times 10^{-2}$ in LB1 against $5.9 \times 10^{-3}$ in Basilisk at $\mathrm{LEVEL} = 11$, which is closer to LB2), it shows that the present serial MATLAB/MEX implementation, with no parallelization applied, completes a simulation across primary and secondary pinch-off in a practical time.
The concentrated mesh is economical in points, between $10\,845$ and $24\,461$ nodes against $5 \times 10^4$ to $7 \times 10^4$ cells of the adaptive mesh of Basilisk at $\mathrm{LEVEL} = 12$, although PALE couples $13$ or $14$ unknowns per node (condensed by exact Schur elimination to $8$ or $9$ fields in the linear solve) in a single system.

\begin{table}[htbp]
    \centering
    \caption{Transient runs: number of accepted time steps up to the final time $t_{\mathrm{end}}$, smallest and median step, and mean number of Newton iterations per step.}
    \label{tab:stats}
    \vspace{4pt}
    \footnotesize
    \setlength{\tabcolsep}{8pt}
    \begin{tabular}{@{}lccccc@{}}
        \toprule
        Run & $t_{\mathrm{end}}$ & Steps & $\Delta t_{\min}$ & $\Delta t$ median & Newton its./step \\
        \midrule
        LB1, continued past pinch-off & $9.46$ & $765$ & $4.2 \times 10^{-4}$ & $0.020$ & $1.9$ \\
        LB2, to primary pinch-off & $9.16$ & $553$ & $4.3 \times 10^{-4}$ & $0.020$ & $1.6$ \\
        LB2, to secondary pinch-off & $9.26$ & $813$ & $8.1 \times 10^{-5}$ & $0.020$ & $1.8$ \\
        LB3, to primary pinch-off & $9.19$ & $801$ & $1.9 \times 10^{-5}$ & $0.015$ & $2.0$ \\
        LB3, to secondary pinch-off & $9.30$ & $2155$ & $6.9 \times 10^{-6}$ & $1.0 \times 10^{-4}$ & $2.0$ \\
        PDd1 & $23.28$ & $528$ & $1.2 \times 10^{-3}$ & $0.060$ & $2.5$ \\
        PDi & $24.77$ & $634$ & $6.4 \times 10^{-4}$ & $0.050$ & $2.4$ \\
        PDd2 & $24.25$ & $575$ & $1.0 \times 10^{-3}$ & $0.060$ & $3.5$ \\
        PDd3 & $24.80$ & $677$ & $7.6 \times 10^{-4}$ & $0.048$ & $2.6$ \\
        SD1 ($A_0 = 0,\; \varepsilon = 0.010$) & $12.00$ & $638$ & $4.4 \times 10^{-3}$ & $0.019$ & $2.0$ \\
        OD1 ($A_0 = 0.05,\; \varepsilon = 0.015$) & $12.00$ & $637$ & $5.0 \times 10^{-3}$ & $0.019$ & $2.0$ \\
        OD2 ($A_0 = 0.05,\; \varepsilon = 0.010$) & $12.00$ & $670$ & $5.0 \times 10^{-3}$ & $0.018$ & $2.0$ \\
        \bottomrule
    \end{tabular}
\end{table}

\section{Conclusions}
\label{sec:conclusions}

We have presented PALE, a fully implicit, monolithic method for capillary two-phase flows in which a diffuse interface is carried by a single structured mesh that is concentrated around it by an elliptic mapping, and in which flow, phase field and mesh are unknowns of one Newton system with an analytical Jacobian.
Because the interface is not a boundary of the mapping, the mesh stays regular through pinch-off, allowing the liquid bridge to be followed across primary breakup, ligament recoil and secondary breakup without remeshing, at about two Newton iterations per step and time steps far above the explicit capillary limit.
With the balanced capillary force, the interface shapes agree with the sharp-interface references of Basilisk and JAM down to neck radii of about $2\varepsilon$, while the faster thinning of the $C = 0.5$ contour in a slender thread is accounted for by the liquid carried in the outer half of the diffuse band.
Directional monitors reproduce the pendant drop obtained with the isotropic monitor using $30\%$ fewer nodes.
On a static drop with $\varepsilon \approx \Delta n_{\min}$, spurious currents remain small and the Laplace pressure jump is recovered within $0.1\%$, while the oscillating drop reproduces linear theory within $1\%$ in frequency and about $5\%$ in damping rate.
Finally, the steady state of a globally unstable jet is computed directly by Newton iterations, without time marching, and its global linear stability analysis recovers the leading unstable eigenvalue of JAM within $2\%$.

Because $\varepsilon$ is a numerical regularization rather than a physical length scale, once the neck radius becomes comparable to $\varepsilon$ the solution depends on $\varepsilon$ and provides a smooth passage across breakup rather than the asymptotic sharp-interface singularity.
Within this scope, PALE extends to flows with topological changes the implicit time integration, direct steady-state computation and global linear stability analysis of JAM, with which it shares the elliptic mappings and the symbolic generation of the equations and analytical Jacobians.

\appendix
\renewcommand{\theequation}{A.\arabic{equation}}
\setcounter{equation}{0}
\section{Phase-field regularizations}
\label{app:implementation}

The analytical Jacobian requires smooth expressions.
The phase field that enters $\rho$, $\mu$ and $\Psi$ is clipped smoothly to $[0, 1]$,
\begin{equation*}
    C_p = \tfrac{1}{2}\Bigl(C + \sqrt{C^2 + \delta_{\mathrm{mix}}^2}\Bigr), \qquad
    C_c = 1 - \tfrac{1}{2}\Bigl((1 - C_p) + \sqrt{(1 - C_p)^2 + \delta_{\mathrm{mix}}^2}\Bigr), \qquad \delta_{\mathrm{mix}} = 10^{-3},
\end{equation*}
so that $\rho = \rho_2 + (1 - \rho_2)C_c$, $\mu = \mu_2 + (1 - \mu_2)C_c$ and $\Psi = 3C_c^2 - 2C_c^3$.
With $s_C = C(1 - C)$, its smooth positive part and the amplitude of the sharpening flux of Eq.~\eqref{eq:allen_cahn} are
\begin{equation*}
    s_+ = \tfrac{1}{2}\Bigl(s_C + \sqrt{s_C^2 + d_S^2}\Bigr), \qquad
    S_f = \frac{s_C}{2\sqrt{2}\,\varepsilon}\left(1 + \frac{s_C}{\sqrt{s_C^2 + d_S^2}}\right), \qquad d_S = 10^{-3},
\end{equation*}
and the normal in that flux is $\nabla C / c_m$ with
\begin{equation*}
    c_m = \sqrt{|\nabla C|^2 + d_C^2 + (d_{C1} s_C)^2}, \qquad d_C = 10^{-4} g_{\max}, \quad d_{C1} = 0.4\, g_{\max}, \quad g_{\max} = \frac{1}{4\sqrt{2}\,\varepsilon}.
\end{equation*}
The first floor acts in the bulk, where $\nabla C \to 0$; the second acts where the gradient vanishes inside the diffuse band, as it does on the axis when the neck closes.

Expanding $\nabla \cdot (S_f \mathbf{n})$ by the chain rule yields a second-derivative term that, combined with $M\nabla^2 C$, has a negative effective diffusivity in the tails of the profile and can amplify grid-scale oscillations.
To avoid this, the sharpening flux $\mathbf{q} = (q_r, q_z) = S_f \mathbf{n}$ is kept in divergence form through two auxiliary nodal unknowns,
\begin{equation}
    Q_\eta = F\bigl(G_\xi q_r - F_\xi q_z\bigr), \qquad
    Q_\xi  = F\bigl(F_\eta q_z - G_\eta q_r\bigr), \qquad
    \nabla \cdot \mathbf{q} = \frac{1}{F J}\left(\frac{\partial Q_\eta}{\partial \eta} + \frac{\partial Q_\xi}{\partial \xi}\right),
    \label{eq:app_Q_flux}
\end{equation}
discretized with centered first differences, which do not respond to the grid-scale mode.
In the steady jet (Section~\ref{sec:steady_jet}), whose mesh is strongly stretched, the diagonal part of the diffusion term is treated in the same way, with two further auxiliary unknowns $(A_\eta, A_\xi) = \bigl(F(G_\xi^2 + F_\xi^2)/J,\; F(G_\eta^2 + F_\eta^2)/J\bigr)$, to avoid a drift of the flow rate along the jet.

\section*{CRediT authorship contribution statement}
\noindent
\textbf{Alfonso Miguel Ga\~n\'an-Calvo:} Conceptualization, Methodology, Software, Investigation, Formal analysis, Validation, Writing -- review \& editing.
\textbf{Jos\'e Mar\'ia L\'opez-Herrera:} Methodology, Software, Investigation, Validation, Writing -- review \& editing.
\textbf{Miguel \'Angel Herrada:} Conceptualization, Methodology, Software, Investigation, Validation, Visualization, Writing -- original draft, Writing -- review \& editing.

\section*{Declaration of competing interest}
\noindent
The authors declare that they have no known competing financial interests or personal relationships that could have appeared to influence the work reported in this paper.

\section*{Funding}
\noindent
This research did not receive any specific grant from funding agencies in the public, commercial, or not-for-profit sectors.

\section*{Data and code availability}
\noindent
PALE is part of the JAM code. The cases of this article will be made available at the JAM website, \url{https://miguelherrada.github.io/JAM/}.

\section*{Acknowledgments}
\noindent
M.~A. Herrada thanks Professor Hang Ding for discussions on his diffuse-interface method during his visit to Beihang University, which helped motivate this work.

\section*{Declaration of generative AI and AI-assisted technologies\\ in the manuscript preparation process}
\noindent
During the preparation of this work the authors used Gemini (Google) and Claude (Anthropic) to draft and revise the text of the manuscript from the authors' working notes and to check the consistency of the text with the figures, the data and the references.
After using these tools, the authors reviewed and edited the content as needed and take full responsibility for the content of the published article.

\newcommand{\doi}[1]{\href{https://doi.org/#1}{\nolinkurl{doi:#1}}}

\end{document}